\ifdefined\pdfoutput\pdfoutput=1\fi
\documentclass[10pt,twocolumn]{article}
\usepackage[utf8]{inputenc}
\usepackage[T1]{fontenc}
\usepackage{lmodern}
\usepackage[margin=0.85in]{geometry}
\usepackage{amsmath}
\usepackage{graphicx}
\usepackage{booktabs}
\usepackage{microtype}
\usepackage{xcolor}
\usepackage{listings}
\usepackage{caption}
\usepackage{tikz}
\usepackage{pgfplots}
\usepackage[hidelinks]{hyperref}
\usepackage{url}
\hypersetup{pdftitle={GPU-Initiated CPU Expert Offload on Intel GPUs},pdfauthor={Siju Samuel}}
\pgfplotsset{compat=1.17}
\usetikzlibrary{arrows.meta,positioning,calc}

\definecolor{gpu}{HTML}{0068B5}
\definecolor{cpu}{HTML}{E96115}
\definecolor{host}{HTML}{808080}
\definecolor{ok}{HTML}{548235}

\newcommand{\us}{\,\textmu s}
\newcommand{\ms}{\,ms}
\newcommand{\code}[1]{\texttt{#1}}
\newcommand{\EtoEBridgeMs}{24.0}
\newcommand{\EtoEGiMs}{22.3}
\newcommand{\EtoEGiHostMs}{22.2}
\newcommand{\EtoEGiBrkMs}{23.3}
\newcommand{\EtoEGainPct}{7}
\newcommand{\MotivFullMs}{24.6}
\newcommand{\MotivEmptyMs}{21.6}
\newcommand{\MotivNoHandMs}{13.7}
\newcommand{\MotivGlueMs}{8}
\newcommand{\MotivFullExtra}{10.8}
\newcommand{\MotivEmptyExtra}{7.8}
\newcommand{\MotivGlueUs}{164}
\newcommand{\EmptyBridgeMs}{21.6}
\newcommand{\EmptyGiMs}{13.1}
\newcommand{\EmptyGiUs}{272}
\newcommand{\GiWaitMs}{9.1}
\newcommand{\BrkCpuUs}{276}
\newcommand{\BrkGapUs}{188}
\newcommand{\BrkTokenMs}{22.3}
\newcommand{\GpuExpertsUs}{84}
\newcommand{\SlotFirstN}{79}
\newcommand{\SlotHot}{44}
\newcommand{\CpuFirstN}{276}
\newcommand{\CpuHot}{264}
\newcommand{\GapHot}{208}
\newcommand{\TputBridge}{211--213}
\newcommand{\TputGi}{210--212}
\newcommand{\TputBridgeHot}{229--245}
\newcommand{\TputGiHot}{225--242}
\newcommand{\AccBridge}{96.0--97.5}
\newcommand{\AccBridgeRuns}{4}
\newcommand{\AccGi}{95.5--96.5}
\newcommand{\AccGiRuns}{5}
\newcommand{\WaitWorkUs}{400}
\newcommand{\WaitCap}{20\,000}
\newcommand{\HostSeenMin}{16}
\newcommand{\HostSeenMax}{24}
\newcommand{\HostLostMin}{76}
\newcommand{\HostLostMax}{84}
\newcommand{\RepubMin}{77}
\newcommand{\RepubMax}{85}
\newcommand{\HostPollUs}{1.3}
\newcommand{\DevPollUs}{0.22}
\newcommand{\PollRatio}{6}
\newcommand{\RobustRounds}{100\,000}
\newcommand{\RobustRepub}{62}
\newcommand{\RTIsoDev}{25}
\newcommand{\GraphLayers}{48}
\newcommand{\GraphOverheadHost}{13}
\newcommand{\GraphOverheadDev}{10}
\newcommand{\BridgeOverheadQone}{27}
\newcommand{\MailboxOverheadQone}{11}
\newcommand{\BridgeOverheadQsixteen}{16}
\newcommand{\MailboxOverheadQsixteen}{40}
\newcommand{\LayerCmp}{36}
\newcommand{\AddElems}{516\,096}
\newcommand{\AnatGapUs}{186}
\newcommand{\AnatOneB}{100}
\newcommand{\AnatSixG}{276}
\newcommand{\AnatPenMin}{55}
\newcommand{\AnatPenMax}{124}
\newcommand{\AnatPerExpertB}{18}
\newcommand{\VerifyRounds}{1\,556\,000}
\newcommand{\FullRounds}{2\,132\,000}
\newcommand{\FullElemsBn}{4.4}
\newcommand{\FullBad}{0}
\newcommand{\FullReplaysZero}{20\,000}
\newcommand{\FullReplaysFifty}{10\,000}
\newcommand{\FullReplaysTwoHundred}{4\,000}
\newcommand{\SharedRtMs}{1.6}
\newcommand{\AloneRtUs}{19}
\newcommand{\VolAloneHost}{0/500}
\newcommand{\VolAloneDev}{0/500}
\newcommand{\PlainAloneHost}{0/500}
\newcommand{\VolShared}{500/500}
\newcommand{\PlainShared}{482/500}
\newcommand{\PlainSharedWrong}{5}
\newcommand{\VolOldSeen}{402}
\newcommand{\StaleCount}{1}
\newcommand{\StaleIters}{3\,000}
\newcommand{\BusyGpuGraph}{7.0}
\newcommand{\BusyBridgeEager}{20.1}
\newcommand{\BusyGpuEager}{16.3}
\newcommand{\BusyMailboxEager}{16.9}
\newcommand{\ThrOneMin}{155}
\newcommand{\ThrOneMax}{168}
\newcommand{\ThrSixSixtyFour}{278}
\newcommand{\ThrSixTwoForty}{282}
\newcommand{\UmSpinUs}{27.8}
\newcommand{\UmTpauseUs}{59.0}
\newcommand{\UmwaitUs}{0.1--0.2}
\newcommand{\GsTwoSixNoGap}{204}
\newcommand{\GsTwoSixGap}{289}
\newcommand{\GsTwoSixLongGap}{392}
\newcommand{\GsOneSixGap}{253}
\newcommand{\GsOneSixNoGap}{255}
\newcommand{\GsKeepSixGap}{196}
\newcommand{\GsKeepSixLongGap}{197}
\newcommand{\GsGapUs}{186}
\newcommand{\GsLongGapUs}{358}
\newcommand{\GsOnsetUs}{82}
\newcommand{\UpiOffSix}{274}
\newcommand{\UpiOnSix}{275}
\newcommand{\PhGuNoGap}{132}
\newcommand{\PhGuGap}{182}
\newcommand{\PhDnNoGap}{42}
\newcommand{\PhDnGap}{60}
\newcommand{\SpBaseSix}{196}
\newcommand{\SpBaseOne}{127}
\newcommand{\SpSixtyFourSix}{156}
\newcommand{\SpSixtyFourOne}{70}
\newcommand{\SpDownSixtyFourSix}{252}
\newcommand{\ExactCases}{64}
\newcommand{\ExactAll}{all bit-identical}
\newcommand{\SevBase}{22.3}
\newcommand{\SevKeepOnly}{19.4}
\newcommand{\SevSplitOnly}{20.1}
\newcommand{\SevBothA}{16.9}
\newcommand{\SevBaseA}{22.2}
\newcommand{\SevExt}{17.0}
\newcommand{\SevInt}{17.1}
\newcommand{\SevAttn}{16.5}
\newcommand{\SevCpuBase}{277}
\newcommand{\SevCpuFinal}{166}
\newcommand{\SevGapBase}{189}
\newcommand{\SevGapAttn}{174}
\newcommand{\SevBest}{16.5}
\newcommand{\SevBestLabel}{120 threads with the XPU attention backend}
\newcommand{\SevGainPct}{26}
\newcommand{\SevBridgeSame}{25.6}
\newcommand{\SevFinalSame}{16.2}
\newcommand{\SevGainBridgePct}{37}
\newcommand{\SevBridgeSpeedup}{1.58}
\newcommand{\SevBestTokS}{61}
\newcommand{\GvPsNoGap}{202}
\newcommand{\GvPsGap}{280}
\newcommand{\GvPsLongGap}{382}
\newcommand{\GvPfNoGap}{205}
\newcommand{\GvPfGap}{282}
\newcommand{\GvPfLongGap}{377}
\newcommand{\GvPfWarmGap}{263}
\newcommand{\GvPsWarmGap}{274}
\newcommand{\GvPsBridge}{24.2}
\newcommand{\GvPsFinal}{17.0}
\newcommand{\GvPfBridge}{25.2}
\newcommand{\GvPfFinal}{16.6}
\newcommand{\GvPfNoWarm}{18.8}
\newcommand{\GvPfWarmSaves}{2.3}
\newcommand{\GvPsWarmSaves}{1.9}
\newcommand{\CmpFinalMin}{16.2}
\newcommand{\CmpFinalMax}{17.0}
\newcommand{\CmpBridgeMin}{24.1}
\newcommand{\CmpBridgeMax}{25.6}
\newcommand{\CmpPoolBridge}{25.2}
\newcommand{\CmpPoolFinal}{16.8}
\newcommand{\CmpBridgeLo}{24.1}
\newcommand{\CmpBridgeHi}{27.4}
\newcommand{\CmpSpeedMin}{1.42}
\newcommand{\CmpSpeedMax}{1.58}
\newcommand{\CmpGainMin}{30}
\newcommand{\CmpGainMax}{37}
\newcommand{\CmpPoolSpeed}{1.50}
\newcommand{\CmpN}{six}
\newcommand{\PrBridge}{24.1}
\newcommand{\PrBase}{22.1}
\newcommand{\PrFinal}{16.5}
\newcommand{\PrFinalCpu}{166}
\newcommand{\PrLaunches}{2}
\newcommand{\PrFinalMin}{16.3}
\newcommand{\PrFinalMax}{16.6}
\newcommand{\PrBridgeMin}{24.1}
\newcommand{\PrBridgeMax}{26.7}
\newcommand{\PrBaseMin}{21.9}
\newcommand{\PrBaseMax}{22.3}
\newcommand{\PrGsm}{94.5}
\newcommand{\PrTput}{212}
\newcommand{\GreedySame}{identical}
\newcommand{\AccMeanBase}{95.2}
\newcommand{\AccMeanFinal}{94.9}
\newcommand{\AccFinalSeedZeroRuns}{94.5, 94.5 and 94.0}
\newcommand{\ColdOneNoGap}{159}
\newcommand{\ColdOneGap}{217}
\newcommand{\ColdSixNoGap}{211}
\newcommand{\ColdSixGap}{282}
\newcommand{\ColdKeepOneGap}{162}
\newcommand{\ColdKeepSixGap}{212}
\newcommand{\ColdSplitOneGap}{80}
\newcommand{\ColdSplitSixGap}{161}
\newcommand{\ColdPerExpert}{10}
\newcommand{\ColdSpreadMax}{9}
\newcommand{\NOneBridge}{25.5}
\newcommand{\NOneBridgeMax}{51.5}
\newcommand{\NOneBridgeFix}{18.3}
\newcommand{\NOneFinal}{16.7}
\newcommand{\NOneBridgeMk}{20.5}
\newcommand{\NOneBridgeAttn}{23.8}
\newcommand{\AttnAllLaunches}{70}
\newcommand{\AttnAllFails}{1}
\newcommand{\NOneMkSaves}{5.0}
\newcommand{\NOneSpeedup}{1.09}
\newcommand{\NOneGainPct}{9}
\newcommand{\UcReps}{3}
\newcommand{\UcBaseSixGap}{279}
\newcommand{\UcBaseSixNoGap}{211}
\newcommand{\UcUncSixGap}{208}
\newcommand{\UcOneSixGap}{266}
\newcommand{\UcOneSixNoGap}{264}
\newcommand{\UcOnePoneSixGap}{263}
\newcommand{\UcTwoPzeroSixGap}{281}
\newcommand{\UcTwoPoneSixGap}{282}
\newcommand{\UcNoSmpSixGap}{282}
\newcommand{\UcBaseGhzGapSzero}{1.4}
\newcommand{\UcBasePowGap}{484}
\newcommand{\UcBaseJGap}{10.7}
\newcommand{\UcUncPowGap}{598}
\newcommand{\UcUncJGap}{11.3}
\newcommand{\UcMkPowGap}{567}
\newcommand{\UcMkJGap}{10.8}
\newcommand{\UcWarmGhzGapSzero}{1.4}
\newcommand{\UcOneJGap}{8.4}
\newcommand{\RepBridge}{24.6}
\newcommand{\RepBase}{22.2}
\newcommand{\RepBaseCpu}{273}
\newcommand{\RepMk}{19.4}
\newcommand{\RepSplit}{19.9}
\newcommand{\RepBoth}{16.9}
\newcommand{\RepBothCpu}{162}
\newcommand{\RepOne}{19.7}
\newcommand{\RepOneCpu}{239}
\newcommand{\RepFinal}{17.0}
\newcommand{\RepLaunches}{5}
\newcommand{\PwBridge}{24.1}
\newcommand{\PwBridgeJ}{16.7}
\newcommand{\PwBase}{22.3}
\newcommand{\PwBaseCpu}{276}
\newcommand{\PwBaseGhzSzero}{1.4}
\newcommand{\PwBaseJ}{15.2}
\newcommand{\PwBaseUnc}{19.1}
\newcommand{\PwBaseUncCpu}{210}
\newcommand{\PwSplitAttn}{18.9}
\newcommand{\PwSplitAttnW}{555}
\newcommand{\PwSplitAttnIdleW}{229}
\newcommand{\PwSplitAttnUnc}{15.9}
\newcommand{\PwSplitAttnUncW}{681}
\newcommand{\PwSplitAttnUncIdleW}{340}
\newcommand{\PwFinal}{16.3}
\newcommand{\PwFinalGhzSzero}{1.9}
\newcommand{\PwFinalGhzSone}{2.2}
\newcommand{\PwFinalW}{631}
\newcommand{\PwFinalJ}{12.4}
\newcommand{\PwFinalIdleW}{247}
\newcommand{\PwLaunches}{3}
\newcommand{\FullBridgeAcc}{94.8}
\newcommand{\FullBridgeTput}{216}
\newcommand{\FullBaseAcc}{95.2}
\newcommand{\FullBaseN}{1\,319}
\newcommand{\FullBaseTput}{217}
\newcommand{\FullFinalAcc}{94.4}
\newcommand{\FullFinalTput}{230}
\newcommand{\FullTritonAcc}{95.2}
\newcommand{\FullTritonTput}{217}
\newcommand{\FullTritonTpot}{16.7}
\newcommand{\FullSe}{0.6}
\newcommand{\PairBaseFinalA}{15}
\newcommand{\PairBaseFinalB}{4}
\newcommand{\PairBaseFinalP}{0.02}
\newcommand{\PairBridgeBaseA}{7}
\newcommand{\PairBridgeBaseB}{12}
\newcommand{\PairBridgeBaseP}{0.36}
\newcommand{\SpyBridgeN}{137}
\newcommand{\SpyBridgeTpot}{24.6}
\newcommand{\SpyBridgeTpotOff}{23.1}
\newcommand{\SpyBaseN}{15}
\newcommand{\SpyBridgeSync}{10}
\newcommand{\SpyBridgeSubmit}{20}
\newcommand{\SpyBridgeGpu}{31}
\newcommand{\SpyBridgeWrap}{24}
\newcommand{\SpyBridgeReplay}{9}
\newcommand{\OldBridgeMs}{24.0}
\newcommand{\OldEmptyBridgeMs}{25.8}
\newcommand{\MotivGlueMsOne}{7.8}
\newcommand{\MotivArithMs}{3.0}
\newcommand{\DraftNote}{}

\title{GPU-Initiated CPU Expert Offload on Intel GPUs:\\ Device-Side Hand-off Pitfalls and the Exposed CPU Step}
\author{Siju Samuel\\ Intel Corporation\\ \texttt{siju.samuel@intel.com}}
\date{December 2026\DraftNote}

\begin{document}
\raggedbottom
\maketitle

\begin{abstract}
Hybrid CPU--GPU inference serves a Mixture-of-Experts (MoE) model that does not fit in GPU memory by computing
some experts on the host CPU, with one CPU hand-off per MoE layer.
Ostinato recently moved this hand-off from host callbacks into GPU kernels on NVIDIA GPUs, through a device-side
mailbox in mapped host memory.
We bring the mechanism to Intel GPUs, in SGLang with kt-kernel's AMX experts on an Arc Pro B60 and a Xeon 6980P.

The B60 does not declare atomic access to host memory shared with the CPU.
A kernel that waits on such memory anyway lost \HostLostMin--\HostLostMax\% of the CPU's updates with atomic loads,
and with plain loads saw host writes only in runs where another process used, or may have used, the device.
With the completion word in device memory mapped into the host, \FullRounds{} round trips, fully checked on the
device, were correct, and a round trip adds \GraphOverheadDev\us{} to a recorded graph.

For Qwen3-30B-A3B (61\,GB) on one 24\,GB B60, the decode step then records into one device graph, the hand-off's
host path of about \MotivGlueMs\ms{} per token is gone, and the CPU expert step it used to hide becomes the critical
path.
We find two causes on the dual-socket Xeon.
Each GPU phase slows the next CPU step by 30--40\%, also under the \code{performance} governor, because the
uncore clock falls from 2.2 to \UcBaseGhzGapSzero\,GHz while the CPU waits; holding it up removes the slowdown.
And the kernel's batch-1 task split leaves most threads idle.
Light DRAM traffic from spare cores during GPU phases and a finer, bit-identical task split shorten the CPU step from
\SevCpuBase{} to \SevCpuFinal\us{} per layer.
With them and SGLang's XPU attention, a token takes \CmpFinalMin--\CmpFinalMax\ms, against
\CmpBridgeMin--\CmpBridgeMax\ms{} for the unchanged host-orchestrated bridge in \CmpN{} same-day comparisons
(\CmpSpeedMin--\CmpSpeedMax$\times$) and \NOneBridgeFix\ms{} for the bridge with the same changes, which help it
too. The CPU-side changes leave every GSM8K answer unchanged; the XPU attention costs 0.8 points (\FullBaseAcc{} to
\FullFinalAcc\%).
\end{abstract}

\section{Introduction}

MoE language models activate a few experts per token, but all expert weights must be resident somewhere.
Qwen3-30B-A3B~\cite{qwen3} has 128 experts per layer and selects 8; its routed experts are 58 of the 61\,GB of
BF16 weights.
A 24\,GB GPU cannot hold it.
Hybrid CPU--GPU inference~\cite{fiddler,ktransformers,hybrimoe,daop} keeps attention, the router and a subset of
experts on the GPU and computes the other experts on the host CPU, which has the memory and, on recent Xeons,
AMX matrix instructions.

The price is one CPU round trip per MoE layer, 48 per decoded token for this model.
KTransformers~\cite{ktransformers} wraps the submit and the sync in host functions that the GPU runtime calls from
inside the stream, which lets a CUDA graph capture the decode step.
The hand-off is still \emph{host-orchestrated}: a host thread is called back, starts the CPU work, and a second
callback blocks the stream until the work is done.
Ostinato~\cite{ostinato} removed the callbacks on NVIDIA GPUs.
A publish kernel writes the activations to mapped host memory and posts a request with a system-scope release.
A host thread runs the cold experts, and a gather kernel acquires completion before the CPU output is added.
The graph then contains no host callbacks.

We started from a port of the host-orchestrated path to Intel GPUs (SGLang~\cite{sglang,sglangsrc} with the
kt-kernel CPU experts~\cite{ktsrc} on an Arc Pro B60).
There the callback is emulated with events and a worker thread, cannot be recorded in a device graph on the released
software stack, and the MoE step runs eagerly between captured graph segments.
At batch size 1 a token takes \MotivFullMs\ms.
With no expert routed to the CPU it takes \MotivEmptyMs\ms, and with the hand-off removed it takes \MotivNoHandMs\ms{}
(Section~\ref{sec:motivation}).
The hand-off, about \MotivGlueMs\ms{} per token, decided latency; part of it, we find in Section~\ref{sec:e2e7}, is
the same CPU slowdown that later lengthens the CPU expert step.

This paper asks what the GPU-initiated hand-off needs on an Intel discrete GPU, and what it buys there.

\paragraph{Contributions.}
\begingroup\csname @beginparpenalty\endcsname=10000 
\begin{itemize}\itemsep 1pt
\item An implementation of GPU-initiated CPU expert offload for Intel GPUs (SYCL and Level Zero) in SGLang and
      kt-kernel. It records into XPU graphs, which on the released software stack cannot hold the host-orchestrated bridge
      (Sections~\ref{sec:design}
      and~\ref{sec:impl}).
\item Measurements of what a kernel that waits on a host write observes on an Arc Pro B60, which does not declare
      atomic support for host memory (Section~\ref{sec:coherence}). Atomic loads of host memory lose most updates.
      Plain loads saw a host write only in runs where another process used, or may have used, the device. The
      result read needs an acquire before it (one stale read in \StaleIters{} without it, none with it). We give two
      remedies and verify them on the device.
\item An end-to-end evaluation on Qwen3-30B-A3B with one B60 and a Xeon 6980P (Section~\ref{sec:eval}).
      The hand-off's host path disappears, but the token improves only from \EtoEBridgeMs\ms{} to \EtoEGiMs\ms{}
      (\RepBridge{} to \RepBase\ms{} in a five-launch repeat), because the CPU expert step, which the hand-off used
      to hide, is now on the critical path.
\item Two causes of that step's length on a dual-socket Xeon, and a fix for each (Section~\ref{sec:faster}).
      A slowdown after each GPU phase, caused by the uncore clock falling while the CPU waits and not prevented
      by the \code{performance} governor, is countered by light DRAM traffic from spare cores, which holds the
      clock up at lower power than raising its minimum.
      A batch-1 task split that leaves most CPU threads idle is replaced by a finer one with bit-identical output.
      With SGLang's native XPU attention backend, a token then takes \CmpFinalMin--\CmpFinalMax\ms,
      \CmpGainMin--\CmpGainMax\% less than with the unchanged host-orchestrated bridge in the same sessions.
      The same changes also speed up the bridge, to \NOneBridgeFix\ms; against it the GPU-initiated path saves
      \NOneGainPct\%.
      The CPU-side changes leave every GSM8K answer unchanged; the XPU attention backend costs 0.8 points.
\end{itemize}
\endgroup

The mechanism is Ostinato's~\cite{ostinato}; reverse offload to a host proxy is older still~\cite{ishmem}, and
KIWI~\cite{kiwi} recently made it programmable.
Our contributions are its behaviour and cost on another vendor's GPU and serving stack, measured on one platform.

\section{Background}
\label{sec:background}

\paragraph{Hybrid MoE layer.}
For a batch of $T$ tokens with hidden size $H$, the router picks $k$ experts per token.
With $N$ experts per layer resident on the GPU, the layer computes
$y = \sum_{j:\,e_j<N} w_j f_{e_j}(x) + \sum_{j:\,e_j\ge N} w_j f_{e_j}(x)$,
the first sum on the GPU and the second on the CPU.
The CPU needs $x$ ($2TH$ bytes in BF16), the expert ids and the weights, and returns $2TH$ bytes.
For one token of Qwen3-30B-A3B that is 4\,KB each way, while the expert weights it touches are megabytes.

\paragraph{Host-orchestrated hand-off.}
In SGLang's KTransformers integration the layer is \emph{submit}, GPU experts, \emph{sync}, add.
Submit copies the inputs to pinned host buffers and enqueues a host function on the GPU stream that starts the CPU
experts once the copies have run.
Sync enqueues a second host function that blocks the stream until the CPU is done, followed by a copy of the result
to the GPU.
On CUDA the host functions are \code{cudaLaunchHostFunc} calls, which a CUDA graph~\cite{cudagraphs} can
contain~\cite{ktransformers,freetoken}.
On Intel GPUs a torch stream is an in-order SYCL queue~\cite{sycl2020}.
Our port of kt-kernel~\cite{ktsrc} emulates the host function with barrier events, a worker thread and a
host-signalled Level Zero~\cite{levelzero} event.
The SYCL graph extension~\cite{syclgraph}, on which torch's XPU graphs are built, records such a queue in a native
mode that rejects host tasks, so this bridge cannot be captured.
Upstream DPC++ has since allowed native recording to capture a restricted host task of its enqueue-functions
extension~\cite{dpcpphosttask}; the bridge does not use it, and we did not test it.

\paragraph{GPU-initiated communication.}
Expert-parallel (EP) serving partitions experts across ranks.
A \emph{dispatch} kernel sends each token to the ranks that own its experts and a \emph{combine} kernel collects
the weighted results~\cite{deepseekv3,deepep}.
Low-latency implementations start these transfers from GPU kernels instead of returning to the host~\cite{gin,dissect}.
When a kernel cannot perform an operation itself, \emph{reverse offload} hands it to a host proxy thread through a
queue in shared memory~\cite{ishmem,kiwi}.
The GPU-initiated CPU hand-off applies the same structure to the CPU experts: the CPU is addressed like one more
rank that owns the cold experts~\cite{ostinato}.

\section{Motivation}
\label{sec:motivation}

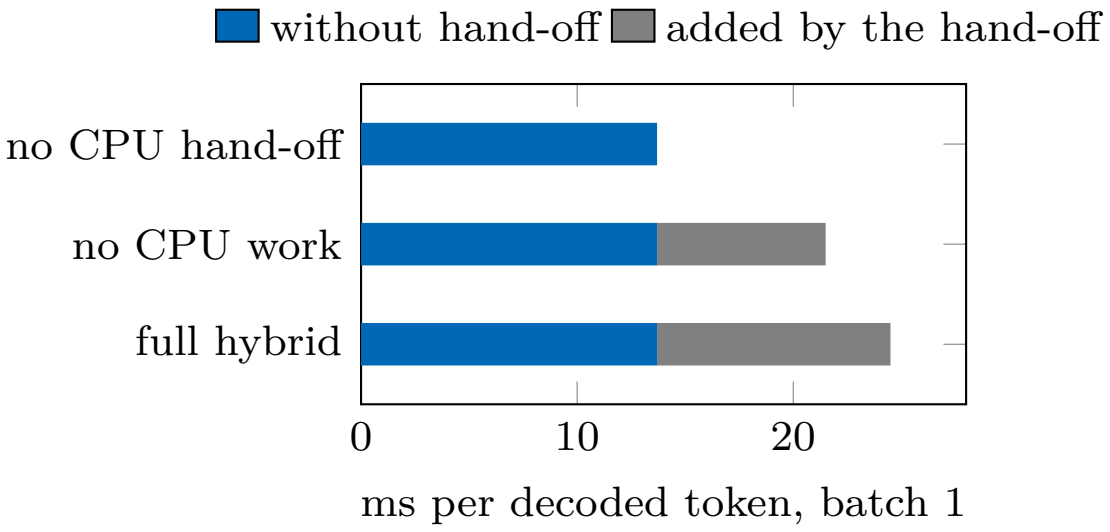
\begin{figure}[t]
\centering
\begin{tikzpicture}
\begin{axis}[xbar stacked, width=0.66\columnwidth, height=3.7cm, bar width=8pt,
  xmin=0, xmax=28, xlabel={ms per decoded token, batch 1}, xlabel style={font=\footnotesize},
  ytick={0,1,2}, yticklabels={full hybrid,no CPU work,no CPU hand-off},
  yticklabel style={font=\footnotesize}, xticklabel style={font=\footnotesize},
  legend style={at={(0.5,1.04)},anchor=south,legend columns=2,font=\footnotesize,draw=none},
  enlarge y limits=0.3]
\addplot[fill=gpu,draw=none] coordinates {(\MotivNoHandMs,0) (\MotivNoHandMs,1) (\MotivNoHandMs,2)};
\addplot[fill=host,draw=none] coordinates {(\MotivFullExtra,0) (\MotivEmptyExtra,1) (0,2)};
\legend{without hand-off, added by the hand-off}
\end{axis}
\end{tikzpicture}
\caption{The host-orchestrated bridge (breakable decode graph, the MoE step eager), session G of
Table~\ref{tab:rep}, five launches each. Removing the CPU's arithmetic saves \MotivArithMs\ms{} per token; removing
the hand-off as well saves another \MotivGlueMsOne\ms.}
\label{fig:motivation}
\end{figure}

Figure~\ref{fig:motivation} shows three variants of the host-orchestrated server at batch size 1.
They are the full hybrid (\MotivFullMs\ms{} per token), the same server with no expert routed to the CPU so that
only the hand-off remains (\MotivEmptyMs\ms), and the server with the CPU hand-off removed (\MotivNoHandMs\ms).
Most of the CPU experts' arithmetic is hidden: removing it saves \MotivArithMs\ms{} per token, although the CPU
step takes about \RepBaseCpu\us{} per layer (Table~\ref{tab:rep}).
In an earlier session with two launches each (30 November) the bridge without CPU experts was not faster at all
(\OldEmptyBridgeMs{} against \OldBridgeMs\ms), so how much of the arithmetic the hand-off hides varies between
sessions; the five-launch repeat is the one we use.
The roughly \MotivGlueMs\ms{} are the hand-off's host path, taken 48 times per token: the wrapper's Python, the
copies to and from pinned buffers, and the event bridge.

Two things keep that work on the host.
First, the bridge consists of host callbacks, which the graph runtime will not record, so the step cannot move into
the decode graph.
Second, even where host callbacks can be recorded, each one is a round trip through a host thread.
An earlier build of the stack did record SYCL host tasks; there, the host-task mode of kt-kernel's bridge cost
60--77\us{} per callback in our measurements, two per layer.

\section{Design}
\label{sec:design}

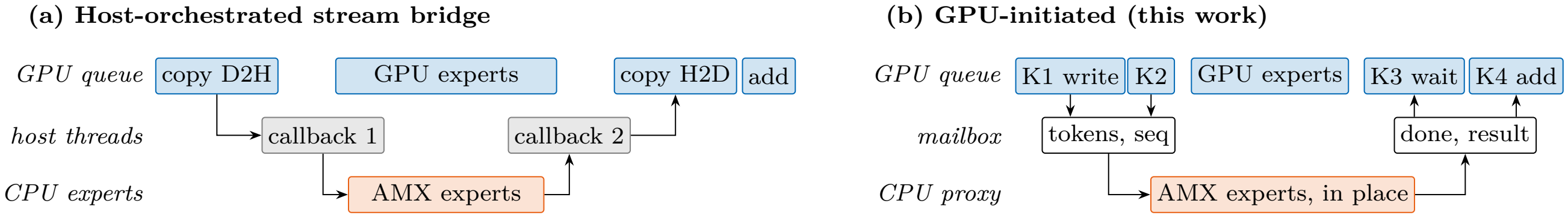
\begin{figure*}[t]
\centering
\resizebox{\textwidth}{!}{%
\begin{tikzpicture}[font=\footnotesize, box/.style={draw, rounded corners=1pt, minimum height=12pt, inner sep=2pt},
  g/.style={box, fill=gpu!18, draw=gpu}, c/.style={box, fill=cpu!18, draw=cpu}, h/.style={box, fill=host!18, draw=host},
  lane/.style={font=\footnotesize\itshape, anchor=east}, ar/.style={-{Stealth[length=4pt]}}]
\node[anchor=west,font=\footnotesize\bfseries] at (-1.6,2.3) {(a) Host-orchestrated stream bridge};
\node[lane] at (0,1.6) {GPU queue};
\node[lane] at (0,0.9) {host threads};
\node[lane] at (0,0.2) {CPU experts};
\node[g, minimum width=1.15cm] (a1) at (0.75,1.6) {copy D2H};
\node[g, minimum width=2.6cm] (a2) at (3.45,1.6) {GPU experts};
\node[g, minimum width=1.15cm] (a3) at (6.15,1.6) {copy H2D};
\node[g, minimum width=0.6cm] (a4) at (7.25,1.6) {add};
\node[h, minimum width=1.25cm] (b1) at (2.0,0.9) {callback 1};
\node[h, minimum width=1.25cm] (b2) at (4.9,0.9) {callback 2};
\node[c, minimum width=2.3cm] (c1) at (3.45,0.2) {AMX experts};
\draw[ar] (a1.south) |- (b1.west);
\draw[ar] (b1.south) |- (c1.west);
\draw[ar] (c1.east) -| (b2.south);
\draw[ar] (b2.east) -| (a3.south);
\begin{scope}[xshift=10.1cm]
\node[anchor=west,font=\footnotesize\bfseries] at (-1.6,2.3) {(b) GPU-initiated (this work)};
\node[lane] at (0,1.6) {GPU queue};
\node[lane] at (0,0.9) {mailbox};
\node[lane] at (0,0.2) {CPU proxy};
\node[g, minimum width=1.05cm] (k1) at (0.7,1.6) {K1 write};
\node[g, minimum width=0.55cm] (k2) at (1.65,1.6) {K2};
\node[g, minimum width=1.7cm] (ge) at (3.05,1.6) {GPU experts};
\node[g, minimum width=1.05cm] (k3) at (4.75,1.6) {K3 wait};
\node[g, minimum width=1.0cm] (k4) at (5.95,1.6) {K4 add};
\node[box, minimum width=1.5cm] (m1) at (1.15,0.9) {tokens, seq};
\node[box, minimum width=1.6cm] (m2) at (5.35,0.9) {done, result};
\node[c, minimum width=2.6cm] (p1) at (3.2,0.2) {AMX experts, in place};
\draw[ar] (k1.south) -- (k1.south |- m1.north);
\draw[ar] (k2.south) -- (k2.south |- m1.north);
\draw[ar] (m1.south) |- (p1.west);
\draw[ar] (p1.east) -| (m2.south);
\draw[ar] (k3.south |- m2.north) -- (k3.south);
\draw[ar] (k4.south |- m2.north) -- (k4.south);
\end{scope}
\end{tikzpicture}}
\caption{One hybrid MoE layer. (a) The host is called back twice and two copy commands move the data.
(b) Four kernels on the GPU's in-order queue and a polling CPU thread; nothing on the host touches the queue.}
\label{fig:design}
\end{figure*}

We follow the structure Ostinato introduced on CUDA~\cite{ostinato}: a kernel posts the request, a CPU thread
serves it, and a kernel acquires completion (Figure~\ref{fig:design}b).
We describe our version in full because its wait and its completion word must differ on Intel GPUs.

\subsection{The CPU as a rank}

We treat the layer as expert parallelism over two ranks.
The GPU owns the experts with physical index below $N$; the CPU owns the rest.
\emph{Dispatch} delivers the token batch and its routing to the CPU rank's receive buffer, and \emph{combine}
waits for the CPU rank and accumulates its output into the GPU's.
Both are kernels on the in-order queue that runs the rest of the model.
The prototype sends every token of the batch to the CPU rank and lets the CPU skip GPU-owned experts, instead of
compacting the batch per rank; at decode batch sizes almost every token has a CPU expert.
Unlike Ostinato, it posts a request in every layer, even when no token has a CPU expert.

\subsection{Mailbox}

The mailbox is allocated once per model as host unified shared memory (USM) on the GPU's context, which the device
addresses directly over PCIe~\cite{sycl2020}.
It holds:
\begin{itemize}\itemsep 0pt
\item a \emph{request} region written only by the GPU (layer index, token count, $T\times k$ expert ids and weights,
      $T\times H$ BF16 activations);
\item a \emph{result} region written only by the CPU ($T\times H$ BF16);
\item three control words, each on its own page: \code{submit}, written by the GPU; \code{done}, written by the
      CPU; and \code{ack}, written by the GPU.
\end{itemize}
The CPU expert kernel reads its input and writes its output in these regions, so the CPU side copies nothing.

\subsection{Dispatch and the CPU proxy}

Dispatch is two kernels.
K1 copies the activations, ids and weights into the request region.
K2 increments a sequence counter kept in GPU memory and publishes it in \code{submit} with a system-scope
release store.
The counter lives on the device so that a recorded graph produces a fresh number on every replay.

A proxy thread polls \code{submit}.
When the value changes, the thread reads the layer index and token count, calls that layer's CPU MoE object on the
mailbox regions, and publishes the sequence number in \code{done}.
The GPU cannot interrupt the CPU, so the proxy must poll; it spins while requests arrive and backs off to
100\us{} sleeps after 2\ms{} without one.

\subsection{Combine: a bounded wait on the device}
\label{sec:wait}

K3 polls \code{done} with acquire loads until it equals the sequence number, then stores the number in \code{ack}.
K4 adds the result region to the GPU experts' output in BF16.
K3 runs after the GPU experts, so it polls only while the CPU is the slower side.

The wait is bounded by a poll count (\code{SGLANG\_KT\_GPU\_INITIATED\_MAX\_POLLS}, 4 million by default, about a
second in placement D below).
A kernel that never returns takes the device down with it, so on expiry K3 records a timeout in the mailbox and lets
the queue continue; the proxy reports it.
The output of that step is wrong, the next layers' requests can overwrite inputs the CPU is still reading, so
later steps can be wrong too, and the report is the only signal; a production version would have the host abort
the request.

\subsection{What a kernel can see of host writes}
\label{sec:coherence}

K3 must observe a CPU write while it runs, and K4 must read the CPU's result after it.
SYCL lets a device declare whether it supports atomic access to host allocations concurrently with the host
(\code{aspect::usm\_atomic\_host\_allocations})~\cite{sycl2020}.
The B60 with driver 1.15.39122 does not, and it does not declare it for shared allocations either.
A kernel that polls a host word while the CPU writes it is therefore outside what the device guarantees.
What follows is what we measured, not specified behaviour; the measurements are in Section~\ref{sec:evalwait}.

\emph{Plain loads cannot be relied on.}
With the kernel alone on the device, \code{volatile} loads, and loads the compiler cannot hoist, never observed the
CPU's write while the kernel ran.
With a second process issuing kernels on the same card, they usually did.
Both compile to ordinary cached loads (\code{load.ugm}) without a fence, so a kernel can keep reading a cached copy;
that the second process's work evicts it would explain the difference, but we did not verify it.

\emph{Atomic loads of host memory are not reads.}
A system-scope atomic load observes the CPU's write, but the CPU's store is frequently lost: after the wait times
out, the host itself reads the \emph{old} value from \code{done}.
The behaviour is that of a read followed by a write-back of the value read, with the CPU's store landing in between.
An explicit \code{fetch\_add(0)} behaves the same, and so does every memory order and scope we tried.
The generated code is consistent with this.
The graphics compiler turns every one of these atomic loads into an atomic OR with zero (\code{atomic\_or.ugm}), a
read-modify-write; the acquire adds a cache-invalidating fence, at GPU scope even when system scope is requested.
A read-modify-write of host memory would need PCIe AtomicOps, but the B60 does not enable AtomicOp requests and the
PCIe switch on the card does not route them (Appendix~\ref{app:setup}).
We infer that the operation reaches host memory as a read and a separate write of the value read; we did not trace
the PCIe transactions.

\emph{The result read needs the acquire.}
K4 reads the result region with plain loads.
That is safe only because K3's acquire load comes first.
In a variant whose wait used plain loads (and therefore always timed out), one copy kernel in \StaleIters, starting
about 2\ms{} after the CPU had written the result, read the old result; with the acquire we saw none.

We evaluate two remedies for the completion word.

\emph{(H) Re-publish until acknowledged.}
\code{done} stays in host USM.
After publishing, the proxy keeps checking \code{done} and stores the value again whenever it has been
overwritten, until \code{ack} shows that K3 has seen it.
Once K3 reads the new value, its write-backs carry the new value too, so the exchange converges.
This remedy works around behaviour outside the device's guarantees, and we do not recommend it beyond this study.

\emph{(D) Completion word in device memory.}
\code{done} is allocated in GPU memory and mapped into the host through a Level Zero IPC handle and
\code{mmap}, the way Intel SHMEM maps the completion array of its reverse-offload ring~\cite{ishmemsrc}.
The CPU's store reaches the GPU through the PCI BAR, and K3 polls local memory with atomics.
The mapping is write-combining, so the proxy issues an \code{sfence} after each store, and it needs the GPU's
memory to be reachable through the BAR.
Neither SYCL nor Level Zero specifies when such a store becomes visible to a device atomic; Intel SHMEM relies on
the same behaviour.
No update is lost, and a poll is about \PollRatio{} times cheaper.
The GPU's atomics now act on its own memory, which is the approach we recommend.

Both keep the request and result regions in host memory.
Their plain accesses are ordered only by kernel boundaries and K3's acquire.
On a device without host-allocation atomics that ordering is not guaranteed either, and our evidence for it is
the verification in Section~\ref{sec:verify}.

\subsection{Graph capture}

Nothing in the four kernels refers to host state that changes between replays.
The mailbox addresses are fixed, the token count is fixed per captured batch size, and the sequence number is
computed on the device.
The kernels are therefore recorded like any other, and a replay hands 48 layers to the CPU with no host code on
the GPU's path.
Listing~\ref{lst:wait} shows K3.

\begin{lstlisting}[float=t,caption={The wait kernel K3 (SYCL). \code{dev} is GPU memory, the other pointers are mailbox words. K3 stores \code{ack} after a timeout too.},label=lst:wait]
q.single_task([=] {
  const uint32_t target = dev[0];   // set by K2
  atomic_ref<uint32_t, relaxed, system> d(done[0]);
  uint32_t polls = 0; bool ok = false;
  for (; polls < cap; ++polls)
    if (d.load(acquire, system) == target)
      { ok = true; break; }
  atomic_ref<uint32_t, relaxed, system> a(ack[0]);
  a.store(target, release, system);
  if (!ok) report_timeout(stat, dev);
});
\end{lstlisting}

\section{Implementation}
\label{sec:impl}

The prototype has three parts.

\emph{kt-kernel}~\cite{ktsrc}: 14 lines add a C entry point to each MoE class that runs one forward pass on the
calling thread with caller-owned buffers.
The proxy calls it directly; the library's task queue and its pinned staging buffers are not used.

\emph{Mailbox extension}: about 420 lines of SYCL, compiled with the oneAPI compiler into a Python extension that
shares torch's SYCL context.
It contains the four kernels, the mailbox and the proxy thread.

\emph{SGLang}~\cite{sglangsrc}: about 80 lines in the KTransformers wrapper and the environment registry select
the GPU-initiated path for MoE steps of at most 64 tokens.
With at most 16 running requests, every decode step qualifies.
Longer prefill chunks keep the host-orchestrated bridge: they are not on the latency-critical path, and their CPU
step can take longer than we want a kernel to wait.

\section{Evaluation}
\label{sec:eval}

\paragraph{Setup.}
The host has two Xeon 6980P (128 cores each, AMX), 500\,GB of DDR5 and Intel Arc Pro B60 GPUs (24\,GB); every
experiment uses one GPU.
Software: SGLang main (commit \code{0fde0356}) with our patch, PyTorch 2.14.0+xpu, oneAPI 2026.1, and Linux 6.17.
kt-kernel is version 0.7.2 with the XPU backend of pull request 2251 to the KTransformers repository~\cite{ktsrc}.
For the bridge baseline it also includes a change that keeps kt-kernel's two hand-off threads polling for up to
2\ms{} before they sleep; without it, deep-idle wake-ups of those threads made the bridge slower and its latency
bimodal on this host.
Model: Qwen3-30B-A3B in BF16, 24 of 128 experts per layer on the GPU, 104 on the CPU, 120 kt-kernel threads.
Appendix~\ref{app:setup} lists the server flags and the measurement procedures.
Unless stated otherwise, all numbers come from one measurement session on 30 November and 1 December 2026;
those of Section~\ref{sec:faster} come from 3 and 5 December.
The host is shared with other users, so we interleave the configurations we compare, launch each server three times
and report the median and range.
Decode latency is the marginal time per output token of a 128-token greedy completion at batch size 1, for a math
word problem and a general prompt.
Throughput and accuracy come from GSM8K (200 questions, 16 concurrent requests, non-thinking, temperature 0.7,
top-$p$ 0.8, at most 1024 new tokens, seed 0), run with sgl-eval 0.1.3.

\subsection{Device-side reads of a host write}
\label{sec:evalwait}

\begin{table}[t]
\centering\footnotesize
\setlength{\tabcolsep}{3.5pt}
\caption{A GPU kernel polls a word that a CPU thread writes \WaitWorkUs\us{} after the request, when the kernel is
already polling. ``Seen'' counts round trips in which the kernel observed the write within \WaitCap{} polls, in
each of two runs of 500 round trips on 5 December on one card that no other process used.}
\label{tab:wait}
\resizebox{\columnwidth}{!}{\begin{tabular}{lccc}
\toprule
 & \multicolumn{2}{c}{Host memory, seen} & Device memory, \\
Read in the wait kernel & as is & re-publish (H) & seen (D) \\
\midrule
atomic load, acquire, system scope & 121 / 82 & 500 / 500 & 500 / 500 \\
atomic load, seq\_cst, system scope & 96 / 95 & 500 / 500 & -- \\
atomic load, relaxed, system scope & 101 / 117 & 500 / 500 & 500 / 500 \\
atomic load, acquire, device scope & 93 / 108 & 500 / 500 & -- \\
atomic fetch\_add(0), system scope & 109 / 101 & 500 / 500 & -- \\
volatile load & 0 / 0 & 0 / 0 & 0 / 0 \\
plain load, not hoistable & 0 / 0 & 0 / 0 & 0 / 0 \\
\bottomrule
\end{tabular}
}
\end{table}

A probe isolates the wait.
A kernel publishes a request, a CPU thread answers after a fixed delay, and a wait kernel polls for the answer with
one of several read primitives.
Table~\ref{tab:wait} gives the outcome for both placements of the completion word.

With the word in host memory, atomic loads observe the write in only \HostSeenMin--\HostSeenMax\% of round trips,
whatever the memory order or scope.
With re-publication every round trip succeeds, and the proxy finds its store overwritten in \RepubMin--\RepubMax\%
of them.
One poll costs about \HostPollUs\us.
With the word in device memory, atomic loads observe every write without re-publication, at about
\DevPollUs\us{} per poll.

Plain loads depend on what else runs on the card.
During the runs of Table~\ref{tab:wait}, a monitor of the card's clients (every process's DRM file descriptors and
their engine time) recorded no process other than the probe, and neither \code{volatile} loads nor non-hoistable
plain loads observed the write in either placement.
An earlier run alone on another card gave the same (\VolAloneHost{} for \code{volatile} loads of host memory,
\VolAloneDev{} in device memory, \PlainAloneHost{} for plain loads).
With a second process issuing kernels on the same card, \code{volatile} loads observed \VolShared{} and plain loads
\PlainShared; in \PlainSharedWrong{} of those 500 round trips the copied result was stale.
In one earlier run on another card, without the monitor, \code{volatile} loads of host memory observed
\VolOldSeen{} of 500.

Without the acquire, the result read can also go wrong when the kernel runs alone.
In \StaleIters{} round trips whose wait used plain loads, the CPU always read a correct request, and \StaleCount{}
result copy returned an old result although host memory held the new one.

\subsection{Correctness under load}
\label{sec:verify}

We then checked the design itself, with an acquire wait and a plain-load result copy.
A verification kernel compares three elements (first, middle and last) of every copied result with the expected
value on the device, so that every round trip inside a replayed graph is checked, not just the last one.
The proxy also checks that the plainly stored request header had arrived when the sequence number did.
Per placement we ran 500\,000 eager round trips with random CPU delays, and \GraphLayers-round-trip graphs replayed
20\,000 times with an immediate answer and 2\,000 times with 200\us{} of CPU work.
None of the \VerifyRounds{} round trips per placement was wrong or late, and none timed out.
We repeated the check on 5 December, on another card, comparing every element of every result: per placement
500\,000 eager round trips as before, and the graphs replayed \FullReplaysZero{} times with an immediate answer,
\FullReplaysFifty{} times with 50\us{} and \FullReplaysTwoHundred{} times with 200\us{} of CPU work, in all
\FullRounds{} round trips and \FullElemsBn{} billion elements per placement.
Of these, \FullBad{} were wrong or late and none timed out; a monitor of the card's clients recorded no other process,
except a 10-second copy test of ours that overlapped part of the run in placement H.
A further 44\,000 round trips per placement with a second process on the card were also correct.
The robustness run of the probe (\RobustRounds{} round trips per placement with random CPU work of 0--300\us, every
element of the payload changed and checked) agrees, with re-publication needed in \RobustRepub\% of round trips
in placement H, against \RepubMin--\RepubMax\% in Table~\ref{tab:wait}, whose CPU always answers \WaitWorkUs\us{}
after the request.

\subsection{Cost of the hand-off in isolation}
\label{sec:isolation}

\begin{table}[t]
\centering\footnotesize
\setlength{\tabcolsep}{4pt}
\caption{Time added by one hand-off round trip, CPU answering immediately.}
\label{tab:probe}
\resizebox{\columnwidth}{!}{\begin{tabular}{lcc}
\toprule
\textmu s & done in host (H) & done in device (D) \\
\midrule
Eager, submit and wait: median & 22.6 & 25.4 \\
Eager, submit and wait: 99th percentile & 34.8 & 36.7 \\
In a graph, added per round trip & 12.7 & 10.4 \\
\bottomrule
\end{tabular}
}
\end{table}

Table~\ref{tab:probe} gives the round trip with an empty CPU step.
Submitted eagerly and waited for, the four kernels and the CPU's answer take \RTIsoDev\us{} in placement D.
Recorded in a graph between two GPU matrix products, a round trip adds \GraphOverheadDev\us{} to the replay
(\GraphOverheadHost\us{} in placement H).

\paragraph{Sharing the device.}
K3 occupies the GPU while it polls.
With a second process issuing kernels on the same card, a recorded round trip took \SharedRtMs\ms{} instead of
\AloneRtUs\us{} (time per round trip of a 48-round-trip replay), in both placements.
We did not investigate the cause; switching between the two contexts only at time-slice granularity would
explain it.

\begin{table}[t]
\centering\footnotesize
\setlength{\tabcolsep}{3pt}
\caption{One pass over the model's 48 MoE layers with the real CPU experts and a small GPU kernel standing in for
the GPU experts. ``Overhead'' is the pass minus the time inside the CPU expert kernel, per layer.}
\label{tab:layers}
\resizebox{\columnwidth}{!}{\begin{tabular}{rrrrrrrr}
\toprule
 & CPU & \multicolumn{3}{c}{Pass, ms} & \multicolumn{3}{c}{Overhead, \textmu s per layer} \\
Tokens & experts & bridge & mailbox & mailbox & bridge & mailbox & mailbox \\
 & & eager & eager & in graph & eager & eager & in graph \\
\midrule
1 & 9.30 & 10.58 & 9.82 & 9.81 & 27 & 11 & 11 \\
4 & 26.33 & 26.96 & 26.98 & 26.81 & 13 & 14 & 10 \\
16 & 55.76 & 56.55 & 57.74 & 57.66 & 16 & 41 & 40 \\
\bottomrule
\end{tabular}
}
\end{table}

Table~\ref{tab:layers} repeats the comparison with the model's real CPU experts over all 48 layers.
A small GPU kernel stands in for the GPU experts, so the CPU is the slower side and the pass time is the CPU expert
time plus the hand-off.
At one token the bridge adds \BridgeOverheadQone\us{} per layer and the mailbox \MailboxOverheadQone\us.
At 16 tokens the order reverses, \BridgeOverheadQsixteen\us{} against \MailboxOverheadQsixteen\us.
There K1 and K4 move 64\,KB each way with element-wise loads and stores over PCIe, which is slower than the bridge's
copy commands.
The bridge's \BridgeOverheadQone\us{} per layer at one token is about a sixth of the roughly \MotivGlueUs\us{} per
layer that the hand-off costs in the server (Section~\ref{sec:motivation}).
The rest is the integration's host path around the bridge: SGLang's per-layer Python, its eager kernel submissions
and copies, and the break out of the decode graph.
Light DRAM traffic alone takes about \NOneMkSaves\ms{} per token off the bridge (Section~\ref{sec:e2e7}), so much of
this host work, like the CPU step, runs slower after GPU phases (Section~\ref{sec:faster}).
To split it, we sampled SGLang's scheduler process with py-spy during batch-1 decoding, two launches per path.
Of the bridge's \SpyBridgeN{} samples inside the forward pass, \SpyBridgeGpu\% fall in the eager kernel launches of
the GPU experts, \SpyBridgeWrap\% in the wrapper's own Python, \SpyBridgeSubmit\% in kt-kernel's submit (the copies
into pinned buffers and the enqueue), \SpyBridgeSync\% in its sync (the wait and the copy back) and \SpyBridgeReplay\%
in the captured graph segments.
With the GPU-initiated path the same windows hold only \SpyBaseN{} samples in the forward pass: one graph replay
replaces the eager segments, and the thread then waits for the device.
py-spy reached 75 to 95 samples per second instead of the 200 requested, so each share is uncertain by several
points, and sampling lengthened the bridge's token from \SpyBridgeTpotOff{} to \SpyBridgeTpot\ms.
For the same inputs the two paths return bit-identical CPU expert output (\LayerCmp{} comparisons), and K4's BF16
addition matches torch's on all \AddElems{} elements tested.

\begin{table}[t]
\centering\footnotesize
\setlength{\tabcolsep}{3pt}
\caption{One token through 48 layers with real CPU experts, and $n$ GPU matrix-vector products between handing
the CPU experts over and collecting them, in ms per pass. ``CPU experts'': time inside the CPU expert kernel during
the eager mailbox pass.}
\label{tab:busy}
\resizebox{\columnwidth}{!}{\begin{tabular}{rrrrrrr}
\toprule
GPU kernels & \multicolumn{3}{c}{Eager, ms per pass} & \multicolumn{2}{c}{In a graph} & CPU \\
in between & GPU only & bridge & mailbox & GPU only & mailbox & experts \\
\midrule
0 & 0.98 & 11.13 & 10.46 & 0.43 & 10.46 & 10.10 \\
4 & 5.04 & 10.90 & 10.39 & 2.07 & 10.40 & 9.91 \\
8 & 8.92 & 11.66 & 10.36 & 3.72 & 10.26 & 9.77 \\
16 & 16.30 & 20.06 & 16.93 & 7.00 & 10.47 & 11.47 \\
\bottomrule
\end{tabular}
}
\end{table}

\paragraph{Overlap.}
Table~\ref{tab:busy} gives the GPU work to do while the CPU computes.
Recorded in a graph, the mailbox pass stays at 10.3--10.5\ms, about the CPU experts' time, while the GPU-only pass
grows from 0.4 to \BusyGpuGraph\ms: the GPU's work runs while the CPU computes.
Eagerly, both paths also pay the GPU's launch costs.
At 16 products the GPU alone takes \BusyGpuEager\ms, the mailbox \BusyMailboxEager\ms{} and the bridge
\BusyBridgeEager\ms.

\subsection{End to end}

\begin{table*}[t]
\centering\footnotesize
\caption{Qwen3-30B-A3B on one Arc Pro B60 and a Xeon 6980P. Decode latency: median [min--max] over launches.
Throughput and accuracy: GSM8K, 200 questions, 16 concurrent; values separated by a slash are separate runs with the same seed.
Table~\ref{tab:rep} repeats the bridge and the GPU-initiated path with five launches each and with work removed.}
\label{tab:e2e}
\resizebox{\textwidth}{!}{\begin{tabular}{lllcllcc}
\toprule
Hand-off & Decode graph & GPU experts & Launches & \multicolumn{2}{c}{ms per token, batch 1} & Output tok/s & GSM8K \\
 & & & & math prompt & general prompt & 16 concurrent & \% \\
\midrule
Stream bridge (host-orchestrated) & breakable & first $N$ & 3 & 24.0 [24.0--26.5] & 24.0 [23.9--26.0] & 213 / 211 & 96.5 / 96.5 \\
GPU-initiated, done in device memory (D) & breakable & first $N$ & 3 & 23.3 [23.2--23.5] & 23.3 [23.2--23.4] & -- & -- \\
GPU-initiated, done in host memory (H) & full & first $N$ & 3 & 22.3 [22.1--22.9] & 22.2 [22.1--22.2] & 209 & 96.0 \\
GPU-initiated, done in device memory (D) & full & first $N$ & 3 & 22.4 [22.3--22.6] & 22.2 [22.1--22.4] & 210 / 212 & 96.5 / 96.5 \\
\midrule
Stream bridge (host-orchestrated) & breakable & hot & 3 & 28.3 [24.9--28.9] & 25.6 [25.5--26.1] & 245 / 229 & 96.0 / 97.5 \\
GPU-initiated, done in device memory (D) & full & hot & 3 & 22.9 [22.8--22.9] & 23.7 [23.6--23.7] & 225 / 242 & 95.5 / 96.0 \\
\midrule
Stream bridge (host-orchestrated) & full & first $N$ & 1 & \multicolumn{4}{l}{does not start: graph capture rejects the host task} \\
\bottomrule
\end{tabular}
}
\end{table*}

Table~\ref{tab:e2e} compares the host-orchestrated bridge with the GPU-initiated path in the same build, with
launches interleaved.
With the mailbox the MoE step no longer needs an eager break, and decode runs under a full device graph.
The bridge cannot: capture stops with the runtime's error that a host task is not supported in native recording mode.

At batch size 1 the GPU-initiated path under a full graph takes \EtoEGiMs\ms{} per token, against \EtoEBridgeMs\ms{}
for the bridge, \EtoEGainPct\% less.
Changing only the hand-off and keeping the breakable graph gives \EtoEGiBrkMs\ms.
The two placements of the completion word perform alike (\EtoEGiHostMs\ms{} in host memory).
Throughput at 16 concurrent requests does not change: \TputGi{} against \TputBridge{} tokens/s, and \TputGiHot{}
against \TputBridgeHot{} with hot placement.
Hot placement itself raises throughput by about a tenth for both hand-offs, presumably because at 16 concurrent
requests more of the routed experts are on the GPU.
Table~\ref{tab:layers} predicts this: at 16 tokens the CPU step takes over a millisecond per layer, and the hand-off
is a few percent of it either way.
GSM8K accuracy is \AccGi\% over \AccGiRuns{} GPU-initiated runs and \AccBridge\% over \AccBridgeRuns{} bridge runs;
with 200 questions, one question is 0.5 points.
The greedy completion of a fixed prompt is identical in every configuration.

\subsection{Where the time is now}
\label{sec:breakdown}

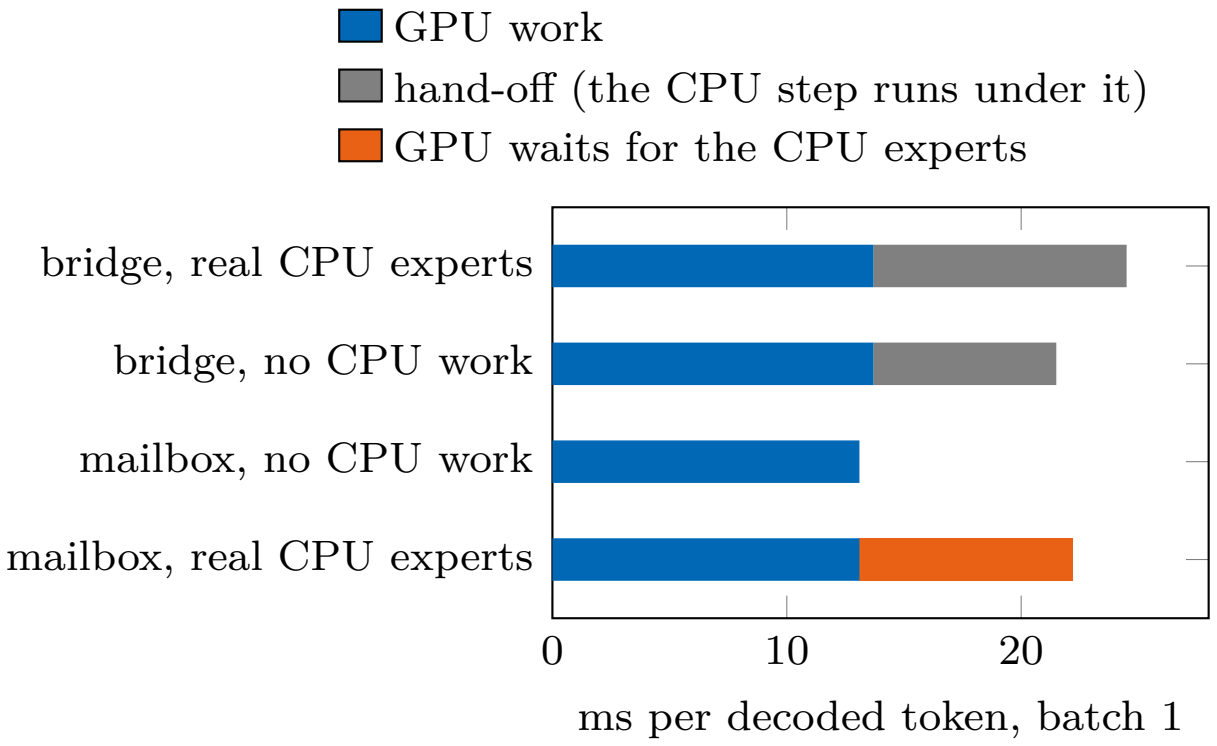
\begin{figure}[t]
\centering
\begin{tikzpicture}
\begin{axis}[xbar stacked, width=0.70\columnwidth, height=4.3cm, bar width=8pt,
  xmin=0, xmax=28, xlabel={ms per decoded token, batch 1}, xlabel style={font=\footnotesize},
  ytick={0,1,2,3}, yticklabels={{mailbox, real CPU experts},{mailbox, no CPU work},{bridge, no CPU work},{bridge, real CPU experts}},
  yticklabel style={font=\footnotesize}, xticklabel style={font=\footnotesize},
  legend style={at={(0.3,1.04)},anchor=south,legend columns=1,font=\footnotesize,draw=none,cells={anchor=west}},
  enlarge y limits=0.2]
\addplot[fill=gpu,draw=none] coordinates {(\EmptyGiMs,0) (\EmptyGiMs,1) (\MotivNoHandMs,2) (\MotivNoHandMs,3)};
\addplot[fill=host,draw=none] coordinates {(0,0) (0,1) (\MotivEmptyExtra,2) (\MotivFullExtra,3)};
\addplot[fill=cpu,draw=none] coordinates {(\GiWaitMs,0) (0,1) (0,2) (0,3)};
\legend{GPU work, hand-off (the CPU step runs under it), GPU waits for the CPU experts}
\end{axis}
\end{tikzpicture}
\caption{Token time with and without the CPU's arithmetic, session G (Table~\ref{tab:rep}). The mailbox removes the
hand-off's cost, and the CPU step, no longer hidden, takes its place.}
\label{fig:breakdown}
\end{figure}

The \EtoEGainPct\% understates what changed.
Figure~\ref{fig:breakdown} adds the same servers with the CPU's work removed: no expert routed to the CPU for the
bridge, and an immediate answer of zeros from the proxy for the mailbox.
With the bridge that server takes \EmptyBridgeMs\ms{} per token, \MotivArithMs\ms{} less than the real one.
With the mailbox it takes \EmptyGiMs\ms, below the \MotivNoHandMs\ms{} of the bridge server with the hand-off removed
outright, whose MoE step still runs eagerly.
In the server the hand-off's host path is gone; what remains is its round trip, about \GraphOverheadDev\us{} in
isolation (Table~\ref{tab:probe}), or 0.5\ms{} per token.

What remains is the CPU, and the proxy timestamps every request.
Per layer the CPU expert kernel takes \BrkCpuUs\us{} in the session of Table~\ref{tab:e2e} (\RepBaseCpu\us{} in
session G).
Between publishing \code{done} and the next request, \BrkGapUs\us{} pass, which is everything the GPU does outside
the MoE step.
Their sum times 48 is \BrkTokenMs\ms, the measured token time, as it must be if the proxy saw every layer: the two
intervals tile the token.
The GPU's own experts and the mailbox kernels take about \GpuExpertsUs\us{} per layer (the \EmptyGiUs\us{} of the
server without CPU work minus \BrkGapUs\us).
So in every layer the GPU finishes first, and K3 polls for the rest of the CPU step.
Attention for layer $\ell{+}1$ needs the MoE output of layer $\ell$, so at batch size 1 nothing else can fill that
wait.
With the bridge, about \MotivGlueUs\us{} of host work per layer ran alongside the CPU step and hid most of it.
That host work is itself CPU work, and Section~\ref{sec:e2e7} shows that it too gets faster when the CPU is kept
from idling.

\begin{table}[t]
\centering\footnotesize
\caption{CPU expert step for one token when $c$ of its 8 experts are on the CPU, 48 layers, recorded in a graph.
Right column: \AnatGapUs\us{} of GPU work separates consecutive hand-offs, as in the server. Expert ids are fixed
across replays; with one or two CPU experts per token the 48 layers' CPU weights (226 and 453\,MB per socket) fit in
a socket's 504\,MiB L3, so those rows are cache-warm. The same holds for Tables~\ref{tab:threads},
\ref{tab:gapsweep} and~\ref{tab:split}; Table~\ref{tab:cold} redraws the ids for every replay.}
\label{tab:anatomy}
\begin{tabular}{crr}
\toprule
CPU experts & \multicolumn{2}{c}{CPU step, \textmu s per layer} \\
per token & back to back & GPU work between \\
\midrule
0 & 18 & 19 \\
1 & 100 & 155 \\
2 & 118 & 242 \\
3 & 156 & 255 \\
4 & 175 & 259 \\
6 & 204 & 276 \\
8 & 226 & 309 \\
\bottomrule
\end{tabular}

\end{table}

\begin{table}[t]
\centering\footnotesize
\setlength{\tabcolsep}{3pt}
\caption{CPU expert step, \textmu s per layer, against the number of kt-kernel threads (two NUMA pools).}
\label{tab:threads}
\resizebox{\columnwidth}{!}{\begin{tabular}{rrrrr}
\toprule
 & \multicolumn{2}{c}{1 CPU expert} & \multicolumn{2}{c}{6 CPU experts} \\
Threads & back to back & GPU work between & back to back & GPU work between \\
\midrule
16 & 103 & 162 & 457 & 457 \\
32 & 99 & 156 & 278 & 294 \\
64 & 101 & 157 & 214 & 278 \\
120 & 100 & 155 & 204 & 276 \\
240 & 107 & 168 & 200 & 282 \\
\bottomrule
\end{tabular}
}
\end{table}

\paragraph{The CPU step is a latency per call.}
Table~\ref{tab:anatomy} varies how many of a token's 8 experts are on the CPU.
The step is far from proportional to the work: one expert costs \AnatOneB\us{} (cache-warm, see the caption of Table~\ref{tab:anatomy}), and each further
expert about
\AnatPerExpertB\us.
With the expert ids redrawn for every replay, so that the weights come from DRAM as in decoding, one expert costs
\ColdOneNoGap\us{} and each further expert about \ColdPerExpert\us{} (Table~\ref{tab:cold}).
With GPU work between consecutive hand-offs, as in the server, every row with CPU experts is
\AnatPenMin--\AnatPenMax\us{} slower, and six experts take \AnatSixG\us, the server's figure.
Table~\ref{tab:threads} varies the threads.
One CPU expert costs \ThrOneMin--\ThrOneMax\us{} with anything from 16 to 240 threads.
Six experts need about 64 threads (\ThrSixSixtyFour\us) and do not get faster beyond that (\ThrSixTwoForty\us{}
with 240).
Section~\ref{sec:faster} finds the causes of both effects.

This is why expert placement does not help at batch size 1.
Placing the most frequently routed experts on the GPU lowered the CPU's share of top-$k$ slots on the math prompt
from \SlotFirstN\% to \SlotHot\%, but the CPU step only went from \CpuFirstN\us{} to \CpuHot\us{} per layer.
The expert-index remapping that placement adds raised the GPU's part from \BrkGapUs\us{} to \GapHot\us, so the
token did not get faster (Table~\ref{tab:e2e}).

The step that bounds this hybrid is therefore set by how the CPU kernel parallelizes one small problem and by what
happens to the CPU between calls, not by the volume of weights it reads.
Every microsecond removed from it is worth 48\us{} per token, down to the \EmptyGiMs\ms{} floor.

\subsection{Waiting in a low-power state}

The proxy burns a core while it waits.
Xeons with WAITPKG can wait in a light sleep state with \code{UMWAIT}, which is armed on a memory address, or with
\code{TPAUSE}, which is timed only~\cite{sdm}.
On our host \code{UMWAIT} returned after \UmwaitUs\us{} whatever address it was armed on, including ordinary
heap memory that nothing wrote, so we could not test whether a GPU's store wakes it.
\code{TPAUSE} waits up to the operating system's limit of 50\us{} and raised the median isolated round trip from
\UmSpinUs\us{} to \UmTpauseUs\us{} (a separate run from Table~\ref{tab:probe}).
We did not compare the power of the two ways of waiting.

\section{Shortening the CPU Step}
\label{sec:faster}

This section finds why the CPU expert step is long and shortens it, with the hand-off unchanged.
Its measurements were taken on 3 and 5 December 2026 with the same software and configuration as
Section~\ref{sec:eval}, plus the changes described here.
Configurations compared in one table ran as interleaved launches on the same day.
Each microbenchmark row is one run of 15 to 60 graph replays (150 in the utilization runs) after at least three
warm-up replays.
Three repetitions on one day (Table~\ref{tab:cold}) agree within \ColdSpreadMax\us{} for six CPU experts, and six CPU
experts at the server's gap read 280--289\us{} in runs on different days, so differences below about 10\us{} are
within day-to-day variation.

\subsection{The step slows down after every GPU phase}

\begin{table}[t]
\centering\footnotesize
\setlength{\tabcolsep}{3.5pt}
\caption{CPU expert step (\textmu s per layer, one token, 48 layers in a graph) against the measured GPU time
between consecutive hand-offs; the first row has no extra GPU work. The server's gap is about \GsGapUs\us. Last
column: light DRAM traffic from 8 spare cores.}
\label{tab:gapsweep}
\begin{tabular}{rrrrr}
\toprule
GPU gap & \multicolumn{2}{c}{Two sockets} & One socket & Two sockets, \\
\textmu s & 1 expert & 6 experts & 6 experts & DRAM traffic, 6 \\
\midrule
12 & 103 & 204 & 255 & 202 \\
47 & 94 & 199 & 251 & -- \\
82 & 105 & 222 & -- & -- \\
186 & 160 & 289 & 253 & 196 \\
358 & 160 & 392 & -- & 197 \\
\bottomrule
\end{tabular}

\end{table}

Table~\ref{tab:gapsweep} varies how long the GPU works between two hand-offs.
With the experts on both sockets, the step for six CPU experts grows from \GsTwoSixNoGap\us{} with no gap to
\GsTwoSixGap\us{} at the server's gap of \GsGapUs\us{} and \GsTwoSixLongGap\us{} at \GsLongGapUs\us.
The growth sets in between 47 and \GsOnsetUs\us{} and is large by \GsGapUs\us.
With the experts on one socket the step is longer to begin with, but it does not grow (\GsOneSixNoGap{} and
\GsOneSixGap\us).
At the server's gap one socket is therefore faster than two sockets without DRAM traffic, but slower than two
sockets with it (\GsKeepSixGap\us); Section~\ref{sec:e2e7} combines one socket with the finer split of
Section~\ref{sec:split} in the server.

\begin{table}[t]
\centering\footnotesize
\setlength{\tabcolsep}{3pt}
\caption{CPU expert step (\textmu s per layer, one token, 48 layers in a graph) with the expert ids of every layer
drawn from 16 random sets that change between replays, so that the weights come from DRAM as in decoding; the first
rows keep one fixed set, as the other microbenchmarks do. Median [min--max] of three runs, 5 December, \code{powersave}.}
\label{tab:cold}
\resizebox{\columnwidth}{!}{\begin{tabular}{lrrr}
\toprule
 & \multicolumn{3}{c}{CPU experts per token} \\
Expert ids, CPU settings, GPU gap & 1 & 2 & 6 \\
\midrule
fixed ids, shipped split, no gap & 108 [106--109] & 135 [130--143] & 203 [201--203] \\
fixed ids, shipped split, 186\us{} gap & 164 [163--166] & 220 [216--247] & 278 [277--286] \\
\midrule
redrawn ids, shipped split, no gap & 159 [159--162] & 169 [169--171] & 211 [210--212] \\
redrawn ids, shipped split, 186\us{} gap & 217 [216--218] & 222 [222--228] & 282 [282--282] \\
\midrule
redrawn ids, DRAM traffic, no gap & 162 [160--164] & 172 [170--178] & 215 [212--219] \\
redrawn ids, DRAM traffic, 186\us{} gap & 162 [160--162] & 174 [171--179] & 212 [212--218] \\
\midrule
redrawn ids, DRAM traffic, split 64, no gap & 82 [82--90] & 94 [94--101] & 164 [164--165] \\
redrawn ids, DRAM traffic, split 64, 186\us{} gap & 80 [80--84] & 93 [93--94] & 161 [161--161] \\
\bottomrule
\end{tabular}
}
\end{table}

Table~\ref{tab:cold} repeats the measurement with the expert ids redrawn for every replay, three times each.
The growth is the same when the weights come from DRAM: one CPU expert takes \ColdOneNoGap{} and \ColdOneGap\us{}
without and with the server's gap, six take \ColdSixNoGap{} and \ColdSixGap\us.

\begin{table}[t]
\centering\footnotesize
\setlength{\tabcolsep}{3pt}
\caption{Phases of the CPU expert kernel for six CPU experts, median \textmu s per call, from kt-kernel's built-in
profiler. ``Kernel'' runs on each socket in parallel; ``dispatch, merge'' is the rest of the proxy-measured step.
The profiling build's step is up to 8\% longer than that of Table~\ref{tab:gapsweep}.}
\label{tab:phases}
\resizebox{\columnwidth}{!}{\begin{tabular}{llrrrrrr}
\toprule
 & GPU gap & gate/up & down & other & kernel & dispatch, & step \\
 & & & & phases & per socket & merge & \\
\midrule
Two sockets & none & 132 & 42 & 14 & 191 & 29 & 220 \\
Two sockets & server-like & 182 & 60 & 23 & 269 & 36 & 305 \\
One socket & none & 153 & 72 & 14 & 244 & 15 & 259 \\
One socket & server-like & 152 & 72 & 15 & 243 & 16 & 259 \\
\bottomrule
\end{tabular}
}
\end{table}

kt-kernel's built-in profiler (Table~\ref{tab:phases}) shows that this is not a wake-up cost.
On two sockets every phase gets slower by a similar factor: the gate and up projections take \PhGuGap\us{} instead
of \PhGuNoGap\us, and the down projection \PhDnGap\us{} instead of \PhDnNoGap\us.
The kernel's work is mostly streaming expert weights from memory, so a uniform slowdown points at the memory side of
the chip.

A thread pair that bounced one cache line between the sockets every few microseconds during the gaps changed
nothing (\UpiOnSix{} against \UpiOffSix\us), so the link between the sockets going idle is not the cause.
Light DRAM traffic from eight spare cores, four per socket at about 14\,GB/s in total or roughly 2\% of the
memory bandwidth, removes the growth completely: the step takes \GsKeepSixGap{} and \GsKeepSixLongGap\us{} at the two
longest gaps (Table~\ref{tab:gapsweep}), and with redrawn ids one and six CPU experts take \ColdKeepOneGap{} and
\ColdKeepSixGap\us{} at the server's gap (Table~\ref{tab:cold}).
\begin{table*}[t]
\centering\footnotesize
\caption{CPU expert step (\textmu s per layer, one token, 48 layers in a graph, expert ids redrawn every replay)
without and with the server's GPU gap, while every uncore domain's clock and the RAPL energy counters were read every
5\,ms. Uncore: median clock of each socket's three compute dies; power and energy: both CPU packages, for six CPU
experts at the gap, energy per 48-layer pass. Median of \UcReps{} runs, 5 December, \code{powersave}.}
\label{tab:uncore}
\begin{tabular}{lccccccc}
\toprule
 & \multicolumn{2}{c}{1 CPU expert} & \multicolumn{2}{c}{6 CPU experts} & Uncore, GHz & CPU power & CPU energy \\
Configuration & no gap & gap & no gap & gap & socket 0 / 1 & W & J per pass \\
\midrule
two sockets, default & 158 & 214 & 211 & 279 & 1.4 / 1.4 & 484 & 10.7 \\
uncore minimum raised to its maximum & 157 & 152 & 209 & 208 & 2.2 / 2.2 & 598 & 11.3 \\
DRAM traffic on 8 spare cores & 160 & 158 & 213 & 211 & 2.2 / 2.2 & 567 & 10.8 \\
proxy's gap-only keep-warm & 159 & 203 & 211 & 272 & 1.4 / 1.4 & 497 & 10.9 \\
experts on one socket (60 threads) & 190 & 195 & 264 & 266 & 2.2 / 1.2 & 390 & 8.4 \\
\bottomrule
\end{tabular}

\end{table*}

\paragraph{The uncore clock.}
The host runs the \code{powersave} governor with the \code{balance\_performance} energy preference, and its uncore
frequency scaling is on.
Its efficiency-latency control (ELC) uses a floor frequency instead of the hardware's own minimum when the average
core utilization of a power domain falls below a threshold~\cite{linuxuncore}; here the threshold is 11\% and the
floor 1.2\,GHz on the compute dies.
We read every uncore domain's current clock (a sysfs file only root can read) every 5\,ms while the benchmark ran
(Table~\ref{tab:uncore}); the sampling changes the step by about 1\% (\UcNoSmpSixGap\us{} without it).
Without a gap the compute dies of both sockets run at 2.2\,GHz, their maximum.
At the server's gap their median clock is \UcBaseGhzGapSzero\,GHz, and six CPU experts take \UcBaseSixGap\us{} instead
of \UcBaseSixNoGap.
With every domain's minimum frequency raised to its maximum, the clock stays at 2.2\,GHz and the growth disappears
(\UcUncSixGap\us{} at the gap); with the DRAM traffic the clock stays at 2.2\,GHz as well.
Core utilization does not explain the drop.
We also read every CPU's busy time from \code{/proc/stat} every 20\,ms in two more runs per configuration.
kt-kernel's workers spin between calls, so the compute die that holds most of them stays 50\% busy (one hardware
thread of each core) with and without the gap, and the other two dies are about 6\% and under 1\% busy in both
cases, below the 11\% threshold, yet without the gap they run at 2.2\,GHz.
The three compute dies of a socket always read the same clock.
So the utilization the operating system sees does not decide the clock: it falls during the GPU phases, and
continuous light DRAM traffic keeps it up (the proxy's gap-only traffic does not, in this benchmark; see below).
The slowdown is therefore the uncore clock, which falls while the CPU waits for the GPU, and a slower uncore fits the
uniform slowdown of every kernel phase in Table~\ref{tab:phases}.
Earlier work measured the uncore control loop on Skylake-SP at about 10\,ms~\cite{schone}, about 50 times a GPU
phase here; if Granite Rapids' loop is similar, the effect is a lower uncore clock at the duty cycle of decoding
rather than a clock-down within each phase.
Lowering the uncore clock in phases that do not need it is an established way to save power~\cite{hackenberg,scavenger},
and MAGUS~\cite{magus} found that by default the uncore scales down only near TDP and lowered it during GPU phases
on purpose; here the clock falls without such a runtime, and the lower clock costs latency.

With the experts on one socket, that socket's compute dies stay at 2.2\,GHz during the gaps while the idle socket's
fall to 1.2\,GHz, and the step does not grow (\UcOneSixNoGap{} and \UcOneSixGap\us).
The proxy's location does not explain this: pinned to the idle socket it gives \UcOnePoneSixGap\us, and with the
experts on two sockets, pinning it to either socket gives \UcTwoPzeroSixGap{} and \UcTwoPoneSixGap\us.
Utilization does not explain this either: socket~0's dies are as busy with one socket as with two (50, 6 and
under 1\%). We did not find the cause.

\paragraph{Power.}
Holding the uncore clock up costs power.
At the server's gap the two CPU packages draw \UcBasePowGap\,W by default, \UcUncPowGap\,W with the raised minimum
and \UcMkPowGap\,W with the DRAM traffic.
Because each pass is shorter, the CPU energy per pass grows less, from \UcBaseJGap{} to \UcUncJGap{} and \UcMkJGap\,J.
One socket needs \UcOneJGap\,J per pass, but its step is longer.

\paragraph{Keeping the uncore awake.}
The mailbox proxy knows when the GPU is working: from the moment it publishes \code{done} until the next request.
In that window it lets eight helper threads, pinned to cores kt-kernel does not use, read one cache line per 4\,KiB
page of private 512\,MiB buffers, pausing 1\us{} between 1\,MiB strides.
The helpers stop when a request arrives and when the proxy goes idle.

\begin{table}[t]
\centering\footnotesize
\setlength{\tabcolsep}{4pt}
\caption{The two CPU governors on the same day (5 December). Top: CPU expert step from the 48-layer benchmark of
Table~\ref{tab:gapsweep}. Bottom: the server at batch 1, median [min--max] over launches and the two prompts.
\code{powersave} uses energy preference \code{balance\_performance}, \code{performance} uses \code{performance}.}
\label{tab:gov}
\resizebox{\columnwidth}{!}{\begin{tabular}{lll}
\toprule
 & \code{powersave} & \code{performance} \\
\midrule
\multicolumn{3}{l}{\emph{CPU step, six CPU experts, \textmu s per layer}} \\
no GPU gap & 202 & 205 \\
186\us{} GPU gap & 280 & 282 \\
358\us{} GPU gap & 382 & 377 \\
186\us{} GPU gap, proxy keep-warm & 274 & 263 \\
\midrule
\multicolumn{3}{l}{\emph{Server, ms per token at batch 1 (2 and 3 launches)}} \\
host-orchestrated bridge, breakable graph & 24.2 [24.1--24.2] & 25.2 [24.1--27.4] \\
unchanged GPU-initiated path & 23.0 [22.1--24.0] & 22.1 [22.0--23.8] \\
final: split + keep-warm + XPU attention & 17.0 [16.8--17.0] & 16.6 [16.1--17.0] \\
final without the keep-warm & 18.9 [18.8--19.1] & 18.8 [18.5--19.1] \\
\bottomrule
\end{tabular}
}
\end{table}

\paragraph{The performance governor does not help.}
The host's default is the \code{powersave} governor, so we repeated the benchmark and the server comparison under
the \code{performance} governor, which also sets the energy preference to \code{performance} (Table~\ref{tab:gov}).
Runs under the two governors were interleaved on the same day; each \code{performance} window lasted at most
15~minutes, after which the previous settings were restored.
The step grows with the GPU gap as before: six CPU experts take \GvPfNoGap, \GvPfGap{} and \GvPfLongGap\us{} under
\code{performance}, against \GvPsNoGap, \GvPsGap{} and \GvPsLongGap\us{} under \code{powersave}.
The governor changes the cores' frequency policy and energy preference, but not the energy-performance bias (6) or
the uncore's limits and efficiency-latency control (Appendix~\ref{app:setup}).
In this benchmark the proxy's gap-only keep-warm recovers little of the growth under either governor
(\GvPsWarmGap{} and \GvPfWarmGap\us{} at the server's gap, against \GvPsGap{} and \GvPfGap\us{} without it), and it
leaves the uncore at \UcWarmGhzGapSzero\,GHz (Table~\ref{tab:uncore}).
In the server it saves \GvPsWarmSaves\ms{} per token under \code{powersave} and \GvPfWarmSaves\ms{} under
\code{performance} (\GvPfFinal{} against \GvPfNoWarm\ms), and there it does hold the uncore clock up
(Section~\ref{sec:e2e7}).
Utilization does not separate the two: the die that holds the helpers is about 5\% busy in both, and in the server
the second die is about 20\% busy with and without the keep-warm, against 6\% in the benchmark.
We did not find why the same helpers hold the clock up in the server and not in the benchmark.

\subsection{Batch-1 work leaves most threads idle}
\label{sec:split}

kt-kernel splits each projection into tasks of whole 256-column blocks.
Each socket holds half of every expert's 768 intermediate columns, so its gate and up projections give two blocks
per expert.
With six CPU experts that is 24 tasks for a socket's 60 threads, and each task is a 1\,MB read by one core.
We added a decode-only path that splits the gate and up projections into chunks of 64 columns, 72 tasks per socket,
and converts each chunk's output separately.
The packed weight layout is unchanged.
The change is about 150 lines in kt-kernel, switchable at run time, and its output is \ExactAll{} with the original
build on \ExactCases{} random batch-1 cases at every chunk size.

\begin{table}[t]
\centering\footnotesize
\caption{CPU expert step (\textmu s per layer) at the server's gap with the DRAM traffic on, for different column
chunks per task. ``As shipped'' is kt-kernel's 256-column block.}
\label{tab:split}
\begin{tabular}{llrr}
\toprule
\multicolumn{2}{c}{Columns per task} & \multicolumn{2}{c}{CPU step, \textmu s} \\
gate/up & down & 1 expert & 6 experts \\
\midrule
256 (as shipped) & 256 (as shipped) & 127 & 196 \\
128 & 256 (as shipped) & 97 & 154 \\
64 & 256 (as shipped) & 70 & 156 \\
192 & 256 (as shipped) & 117 & 178 \\
256 (as shipped) & 128 & 126 & 213 \\
256 (as shipped) & 64 & 134 & 252 \\
128 & 128 & 88 & 162 \\
\bottomrule
\end{tabular}

\end{table}

Table~\ref{tab:split} shows the effect with the DRAM traffic on.
Six CPU experts take \SpSixtyFourSix\us{} instead of \SpBaseSix\us, and one expert \SpSixtyFourOne\us{} instead of
\SpBaseOne\us.
With redrawn expert ids the split gives \ColdSplitSixGap{} instead of \ColdKeepSixGap\us{} for six experts and
\ColdSplitOneGap{} instead of \ColdKeepOneGap\us{} for one (Table~\ref{tab:cold}).
Finer chunks for the down projection make the step slower (\SpDownSixtyFourSix\us{} at 64 columns), so we keep the
down projection as shipped; we did not determine why.

\subsection{End to end}
\label{sec:e2e7}

\begin{table*}[t]
\centering\footnotesize
\caption{Qwen3-30B-A3B on one Arc Pro B60 and a Xeon 6980P, GPU-initiated path under a full graph. Decode latency:
median [min--max] over launches and the two prompts. CPU step: medians of the proxy's per-layer measurements (CPU step and GPU gap);
the bridge has no proxy, and session D's launches did not record them.}
\label{tab:e2e7}
\resizebox{0.85\textwidth}{!}{\begin{tabular}{llclll}
\toprule
Session & Configuration & Launches & ms per token, batch 1 & CPU step, \textmu s & GPU gap, \textmu s \\
\midrule
A (3 Dec) & GPU-initiated path of Section~\ref{sec:eval} (base) & 2 & 22.2 [21.9--22.3] & 274 & 188 \\
 & + DRAM traffic on 8 spare cores & 2 & 19.4 [19.4--19.5] & 217 & 188 \\
 & + finer gate/up split & 2 & 20.1 [19.5--20.5] & 229 & 189 \\
 & + both & 2 & 16.9 [16.7--19.8] & 171 & 189 \\
\midrule
B (3 Dec) & base & 3 & 22.3 [22.0--22.9] & 274 & 188 \\
 & + split + external DRAM traffic & 3 & 17.0 [16.8--17.4] & 167 & 189 \\
 & + split + gap-only keep-warm in the proxy & 3 & 17.1 [16.6--18.2] & 175 & 189 \\
 & + native XPU attention backend & 3 & 16.5 [16.0--16.9] & 171 & 174 \\
\midrule
C (5 Dec) & base & 3 & 22.3 [22.1--22.5] & 277 & 188 \\
 & split + keep-warm + XPU attention, 120 threads & 3 & 16.5 [16.0--17.1] & 166 & 174 \\
 & same, 240 threads & 3 & 17.0 [16.8--17.2] & 177 & 173 \\
 & same, 240 threads, Triton attention & 3 & 18.0 [17.6--18.3] & 184 & 189 \\
\midrule
D (5 Dec) & host-orchestrated bridge, breakable graph & 3 & 25.6 [24.1--25.8] & -- & -- \\
 & final: split + keep-warm + XPU attention, 120 threads & 3 & 16.2 [16.0--16.4] & -- & -- \\
\bottomrule
\end{tabular}
}
\end{table*}

Table~\ref{tab:e2e7} gives the server.
Each change alone saves about 2--3\ms{} per token (\SevKeepOnly{} and \SevSplitOnly\ms{} against \SevBaseA\ms), and
together they reach \SevBothA\ms: the two savings add up.
The gap-only keep-warm inside the proxy does as well as continuous traffic from a separate process (\SevInt{}
against \SevExt\ms).
SGLang's native XPU attention backend shortens the GPU's part of each layer from \SevGapBase{} to \SevGapAttn\us,
for \SevAttn\ms.
In session C the best configuration, \SevBestLabel, takes \SevBest\ms{} per token (\SevBestTokS{} tokens/s)
against \SevBase\ms{} for the unchanged GPU-initiated path, \SevGainPct\% less.
In session D, interleaved, the host-orchestrated bridge takes \SevBridgeSame\ms{} and the final configuration
\SevFinalSame\ms, \SevGainBridgePct\% less (\SevBridgeSpeedup$\times$).
The governor comparison of the same day (Table~\ref{tab:gov}) gives \GvPsBridge{} against \GvPsFinal\ms{} and
\GvPfBridge{} against \GvPfFinal\ms, session E (Table~\ref{tab:n1}) \NOneBridge{} against \NOneFinal\ms, and
sessions F and G (Tables~\ref{tab:power} and~\ref{tab:rep}) \PwBridge{} against \PwFinal{} and \RepBridge{} against
\RepFinal\ms; pooled over the \CmpN{} comparisons, the medians are \CmpPoolBridge{} and \CmpPoolFinal\ms{}
(\CmpPoolSpeed$\times$).
The bridge varies more between launches, from \CmpBridgeLo{} to \CmpBridgeHi\ms{} in the first three comparisons,
and one prompt of one launch in session E took \NOneBridgeMax\ms.

\begin{table}[t]
\centering\footnotesize
\setlength{\tabcolsep}{3pt}
\caption{Session E (5 December, \code{powersave}): the host-orchestrated bridge with each of the final
configuration's CPU-side changes and its attention backend, interleaved with the final configuration. Median
[min--max] over launches and the two prompts. The bridge's DRAM traffic comes from a separate process, since the
bridge has no proxy to time it.}
\label{tab:n1}
\resizebox{\columnwidth}{!}{\begin{tabular}{lcl}
\toprule
Configuration & Launches & ms per token, batch 1 \\
\midrule
host-orchestrated bridge, breakable graph & 5 & 25.5 [23.9--51.5] \\
bridge + DRAM traffic on 8 spare cores & 3 & 20.5 [20.4--20.8] \\
bridge + XPU attention & 3 & 23.8 [22.7--25.4] \\
bridge + split + DRAM traffic + XPU attention & 5 & 18.3 [17.4--22.1] \\
GPU-initiated, full graph, split + keep-warm + XPU attention & 5 & 16.7 [15.9--17.0] \\
\bottomrule
\end{tabular}
}
\end{table}

All these bridges ran with Triton attention and kt-kernel's shipped split.
Session E separates what the GPU-initiated hand-off contributes from those changes (Table~\ref{tab:n1}).
With the finer split, DRAM traffic and the XPU attention backend, the bridge takes \NOneBridgeFix\ms, and the final
configuration \NOneFinal\ms, \NOneGainPct\% less (\NOneSpeedup$\times$).
Most of the bridge's gain comes from the DRAM traffic alone (\NOneBridgeMk\ms); the XPU attention backend alone
gives \NOneBridgeAttn\ms.
The bridge's host path runs on the same CPU, and it evidently slows down after GPU phases as the CPU expert step
does, so the light traffic helps the host-orchestrated path as well.
On top of that, the GPU-initiated hand-off is worth \NOneGainPct\%.
One launch in session E lost the device while loading the weights and was relaunched.
In session C the final configuration's CPU step was \SevCpuFinal\us{} per layer, down from \SevCpuBase\us.

\begin{table}[t]
\centering\footnotesize
\setlength{\tabcolsep}{3pt}
\caption{Session G (5 December, \code{powersave}): \RepLaunches{} interleaved launches per configuration, median
[min--max] over launches and the two prompts; CPU step and GPU gap are the proxy's per-layer medians. The first block
removes work to locate time; its outputs are not meaningful. With zeros the proxy does no work, so its interval is the
whole layer. The last block uses SGLang's XPU attention.}
\label{tab:rep}
\resizebox{\columnwidth}{!}{\begin{tabular}{lcccc}
\toprule
 & & ms per token & CPU step & GPU gap \\
Configuration & Launches & batch 1 & \textmu s & \textmu s \\
\midrule
bridge (breakable graph) & 5 & 24.6 [23.7--26.6] & -- & -- \\
bridge, no CPU expert & 5 & 21.6 [20.9--23.9] & -- & -- \\
bridge, hand-off removed & 5 & 13.7 [13.6--13.9] & -- & -- \\
GPU-initiated, full graph (base) & 5 & 22.2 [20.8--22.5] & 273 & 188 \\
base, CPU answers zeros & 5 & 13.1 [12.8--13.2] & -- & 273 \\
\midrule
base + DRAM traffic & 5 & 19.4 [18.9--20.3] & 218 & 188 \\
base + finer split & 5 & 19.9 [18.7--20.2] & 224 & 189 \\
base + both & 5 & 16.9 [16.8--17.0] & 162 & 189 \\
\midrule
one socket: split + XPU attention & 5 & 19.7 [19.3--20.2] & 239 & 173 \\
final: split + keep-warm + XPU attention & 5 & 17.0 [16.6--17.2] & 177 & 174 \\
\bottomrule
\end{tabular}
}
\end{table}

Session G repeats the ablations with \RepLaunches{} interleaved launches per configuration (Table~\ref{tab:rep}).
The bridge takes \RepBridge\ms{} and the unchanged GPU-initiated path \RepBase\ms.
The DRAM traffic alone takes the GPU-initiated path to \RepMk\ms, the finer split alone to \RepSplit\ms, and both
to \RepBoth\ms, with the CPU step at \RepBothCpu{} instead of \RepBaseCpu\us; the two savings add up, as in
session A.
The final configuration takes \RepFinal\ms.
With the experts on one socket (120 threads), the finer split and XPU attention, a token takes \RepOne\ms{} and the
CPU step \RepOneCpu\us, so in the server, too, one socket is slower than two sockets with the keep-warm.
One launch in session G also lost the device while loading the weights and was relaunched.

\begin{table*}[t]
\centering\footnotesize
\caption{Session F (5 December, \code{powersave}): the server at batch 1 while the uncore clocks and the energy
counters were read every 10\,ms; \PwLaunches{} interleaved launches per row. Latency: median [min--max] over launches
and the two prompts. Uncore: median clock of each socket's three compute dies. CPU: both packages; GPU: the B60's
card counter. Energy per token: CPU packages, their DRAM and the GPU, times the median latency; it is the total,
including the host's idle draw, not the marginal energy. Rows with a raised
uncore minimum held every domain's minimum at its maximum for the launch.}
\label{tab:power}
\begin{tabular}{lclcccc}
\toprule
 & & ms per token & Uncore, GHz & CPU & GPU & Energy \\
Configuration & Launches & batch 1 & socket 0 / 1 & W & W & J per token \\
\midrule
bridge (breakable graph) & 3 & 24.1 [23.8--26.2] & 1.4 / 1.4 & 566 & 73 & 16.7 \\
GPU-initiated, full graph (base) & 3 & 22.3 [22.2--22.4] & 1.4 / 1.4 & 563 & 75 & 15.2 \\
base, uncore minimum raised & 3 & 19.1 [19.0--19.2] & 2.2 / 2.2 & 687 & 79 & 15.6 \\
base + split + XPU attention, no keep-warm & 3 & 18.9 [18.7--19.1] & 1.4 / 1.4 & 555 & 80 & 12.9 \\
same, uncore minimum raised & 3 & 15.9 [15.7--19.9] & 2.2 / 2.2 & 681 & 85 & 13.0 \\
same + keep-warm (final) & 3 & 16.3 [15.8--19.6] & 1.9 / 2.2 & 631 & 85 & 12.4 \\
\bottomrule
\end{tabular}

\end{table*}

Session F (Table~\ref{tab:power}) repeats the main configurations while the uncore clock and the energy counters
are sampled.
In the server, too, the compute dies run at a median \PwBaseGhzSzero\,GHz on both sockets during decoding, with the
bridge and with the GPU-initiated path.
Raising the uncore's minimum frequency to its maximum takes the GPU-initiated path from \PwBase{} to
\PwBaseUnc\ms{} per token, its CPU step from \PwBaseCpu{} to \PwBaseUncCpu\us, and the configuration with the finer
split and XPU attention from \PwSplitAttn{} to \PwSplitAttnUnc\ms.
The proxy's gap-only keep-warm comes close (\PwFinal\ms), with the uncore at \PwFinalGhzSzero{} and
\PwFinalGhzSone\,GHz.
The CPU packages then draw \PwFinalW\,W, against \PwSplitAttnUncW\,W with the raised minimum and \PwSplitAttnW\,W
with neither.
With the server idle, the raised minimum costs \PwSplitAttnUncIdleW{} instead of \PwSplitAttnIdleW\,W, while the
keep-warm, whose helpers then only poll a flag, costs \PwFinalIdleW\,W.
Because each token is shorter, the energy per token falls even though the power rises: \PwFinalJ\,J for the final
configuration against \PwBridgeJ\,J for the bridge and \PwBaseJ\,J for the unchanged GPU-initiated path.
In the first launch of the raised-minimum and the final rows, the CPU packages drew 70--110\,W more than in the
other two and the CPU step was 219--237\us{} instead of 151--160\us, which suggests other load on the shared host;
those launches give the rows' maxima.

The XPU attention backend failed to start in \AttnAllFails{} of \AttnAllLaunches{} launches, with an out-of-resources
error from the GPU runtime at the first request; every other launch ran normally.
\begin{table}[t]
\centering\footnotesize
\caption{GSM8K accuracy (\%, 200 questions, 16 concurrent) across sampling seeds, measured on 5 December. Values
separated by a slash are separate runs with the same seed; the mean averages each seed's runs first.}
\label{tab:acc}
\resizebox{\columnwidth}{!}{\begin{tabular}{lrrrr}
\toprule
 & \multicolumn{3}{c}{Sampling seed} & \\
Configuration & 0 & 1 & 2 & Mean \\
\midrule
Unchanged GPU-initiated path & 96.5 / 96.5 & 94.0 & 95.0 & 95.2 \\
Final, XPU attention & 94.5 / 94.5 / 94.0 & 96.0 & 94.5 & 94.9 \\
Final, Triton attention & 96.5 & -- & -- & -- \\
\bottomrule
\end{tabular}
}
\end{table}

The greedy completion of the fixed prompt is \GreedySame{} across all configurations of this section.
GSM8K samples at temperature 0.7, so accuracy depends on the sampling seed (Table~\ref{tab:acc}); at 200 questions
one run's standard error is about 1.5 points, and runs with the same seed are nearly deterministic at 16 concurrent
requests (the final configuration scored \AccFinalSeedZeroRuns{} at seed 0).
Averaged over three seeds of 200 questions the final configuration scores \AccMeanFinal\% against \AccMeanBase\%
for the unchanged path.

On the full test set (\FullBaseN{} questions, seed 0) the bridge scores \FullBridgeAcc\%, the unchanged
GPU-initiated path \FullBaseAcc\% and the final configuration \FullFinalAcc\%; one run's standard error is about
\FullSe{} points.
Paired over questions, \PairBaseFinalA{} questions are answered correctly only by the unchanged path and
\PairBaseFinalB{} only by the final configuration (exact McNemar test, $p=\PairBaseFinalP$).
The difference is the XPU attention backend.
The CPU experts' output is bit-identical and the keep-warm changes no arithmetic, and with Triton attention the final
configuration generated exactly the unchanged path's text for every question (\FullTritonAcc\%), at \FullTritonTpot\ms{} per
token at batch 1 (one launch).
A second run of the final configuration with XPU attention reproduced the first one's text for every question, so its
\PairBaseFinalA{} against \PairBaseFinalB{} is not run-to-run noise at this seed; we did not repeat the full test set
at other seeds.
The bridge and the unchanged path differ on \PairBridgeBaseA{} and \PairBridgeBaseB{} questions ($p=\PairBridgeBaseP$).
Throughput at 16 concurrent requests over the full test set is \FullFinalTput{} tokens/s for the final configuration,
\FullTritonTput{} with Triton attention, \FullBaseTput{} for the unchanged path and \FullBridgeTput{} for the bridge.
At 16 concurrent requests the CPU experts run through kt-kernel's prefill path, which the finer split does not
change.

\section{Discussion: Multiple GPUs}

Ostinato runs its mailbox across up to four GPUs, chaining per-GPU graphs~\cite{ostinato}.
AdaOffload~\cite{adaoffload} extends hybrid expert execution to multiple GPUs with a heterogeneous tensor-parallel
layout, in which each NUMA node's CPUs form a worker.
It argues that tensor parallelism suits hybrid execution better than expert parallelism, because EP is prone to load
imbalance with few tokens.
Wang et al.~\cite{cloudslo} pair two consumer GPUs with a dual-socket CPU.

We did not measure a multi-GPU configuration.
Qwen3-30B-A3B fits in four B60s without the CPU, and the larger checkpoints that would need the CPU beside several
B60s were not available on our host.
Our measurements bound what more GPUs would buy on this CPU.
More GPUs shorten the GPU's part of a layer, \BrkGapUs\us{} here, but not the CPU step, which even after
Section~\ref{sec:faster} costs about \ColdSplitOneGap\us{} per call for a single CPU expert whose weights come from DRAM
(Table~\ref{tab:cold}).
A multi-GPU hybrid on this platform would therefore be bound by the CPU's per-call latency.
The exception is layers in which every expert is resident and the CPU is skipped, as Ostinato does.

\section{Limitations}

\emph{Outside declared guarantees.} The B60 does not declare atomic support for host allocations, so the host-memory
results in Section~\ref{sec:coherence} describe unsupported use, and the payload regions rely on ordering that the
device does not promise. Placement D relies on host stores through an IPC-mapped BAR becoming visible to device
atomics, which is not specified either. A driver or hardware change could alter them in either direction.

\emph{One platform.} All results are from one Arc Pro B60 and one Xeon generation.
The visibility rules in Section~\ref{sec:coherence} are properties of this GPU, driver and compiler, and may differ
elsewhere.

\emph{One model, one batch regime.} We measured one model and decode batches of 1 to 16 tokens.
Prefill chunks above 64 tokens still use the host-orchestrated path.

\emph{The wait holds the device.} With another process on the card, a round trip costs \SharedRtMs\ms.
Serving that shares the device needs a wait that yields, which we did not build.

\emph{Failure handling is minimal.} A CPU step that exceeds the poll bound yields a wrong output, possibly also in
the following layers, and a log line.

\emph{No comparison on CUDA.} We did not run the host-function hand-off or Ostinato's mailbox on NVIDIA GPUs and make
no claim about either there.

\emph{The proxy polls.} One CPU core spins during decoding, in addition to the CPU expert threads, which already
spin; the proxy thread is not pinned to a core.

\emph{Payload copies are kernels.} Element-wise access to host memory over PCIe is adequate for a few tokens and
slower than a copy command from about 16 tokens up (Table~\ref{tab:layers}).

\emph{Open questions on the CPU step.} Why one socket is not affected, why the keep-warm holds the uncore clock
up in the server but not in the benchmark, and why finer down-projection tasks are slower, remain open.
The utilization the operating system reports explains none of them.
The keep-warm helpers occupy eight cores for as long as the server runs (they poll a flag when they are not
generating traffic) and use some memory bandwidth during GPU phases. Our power numbers cover the CPU packages, their
DRAM and the GPU card, not the whole host.
Apart from Table~\ref{tab:cold}, the microbenchmarks reuse the same expert ids, so their one- and two-expert rows
are cache-warm.

\emph{The bridge's server cost is decomposed by sampling.} The split of its host path comes from \SpyBridgeN{}
py-spy samples and is coarse; we did not time its parts directly.

\emph{One flaky configuration.} The native XPU attention backend failed to start in \AttnAllFails{} of
\AttnAllLaunches{} launches.

\emph{Accuracy at one seed.} The full GSM8K test set ran at one sampling seed; the XPU attention backend's cost of
0.8 points is measured there and, within noise, on three seeds of 200 questions.

\section{Related Work}

\paragraph{GPU-initiated CPU expert offload.}
Ostinato~\cite{ostinato} targets agent workloads on workstations with up to four consumer GPUs.
It combines a static cross-layer GPU expert pool, split execution of short prefills, and a device-side mailbox in
pinned host memory mapped into every GPU's address space.
A publish kernel posts a request with a system-scope release only when a token has a cold route, a host thread runs
the cold experts, and a gather kernel acquires completion.
On one GPU, where almost every layer has a cold route, Ostinato falls back to per-segment graphs; our single-GPU
setting records the whole decode step although every layer posts a request.
We cite version 2 (25 November 2026), which introduced the device-side mailbox; our design follows it, and our
implementation and measurements postdate it.
We add an Intel GPU implementation in SGLang and kt-kernel, the visibility rules that the wait and the result read
need on that GPU, and an analysis of the CPU step that the mailbox exposes.

\paragraph{Hybrid CPU--GPU MoE inference.}
Fiddler~\cite{fiddler} computes experts on the CPU instead of moving their weights to the GPU and places popular
experts on the GPU from offline profiles.
DAOP~\cite{daop} offloads by observed activation and pre-calculates predicted experts.
HybriMoE~\cite{hybrimoe} adds dynamic scheduling and cache management.
KTransformers~\cite{ktransformers} adds AMX kernels, NUMA-aware weight partitioning and the host-function hand-off
that fits the decode step into one CUDA graph.
FreeToken~\cite{freetoken} captures the copies, a host-function submit node, the concurrent GPU path and a
synchronization node together in a graph, and balances PCIe transfer against CPU execution.
Apto~\cite{apto} lets the CPU and GPU claim experts from two ends of a queue.
IsoMoE~\cite{isomoe} makes outputs independent of placement and reduces CPU memory traffic with a lossless 12-bit
format.
CoX-MoE~\cite{coxmoe} and TriMoE~\cite{trimoe} use AMX CPUs for throughput-oriented offloading, TriMoE together with
near-data processing in DIMMs.
HiNa-MoE~\cite{hinamoe} targets the setting of Section~\ref{sec:faster}, routed experts on the critical path of a
multi-socket AMX CPU at low concurrency, with NUMA-aware task partitioning and decode matrix-vector products
turned into small matrix products; it does not address the CPU's state between calls.
AdaOffload~\cite{adaoffload} and Wang et al.~\cite{cloudslo} scale the hybrid to several GPUs.
DeepSpeed Inference~\cite{dsinference} uses CPU and NVMe memory beside multiple GPUs for models that exceed their
aggregate memory.
MoE-Lightning~\cite{moelightning} pipelines CPU, GPU and I/O work for high-throughput batch inference on
memory-constrained GPUs, and MoE-Balance~\cite{moebalance}, Lv et al.~\cite{lvadaptive} and Huang et
al.~\cite{huangcollab} also divide expert work between the CPU and the GPU.
PowerInfer~\cite{powerinfer} applies the hot/cold split to the neurons of dense and MoE models.
llama.cpp~\cite{llamacpp}, widely used for local inference, can keep the expert tensors of chosen layers in host memory
and compute them on the CPU, with the host orchestrating every layer.

\paragraph{GPU-initiated communication and reverse offload.}
GPUfs~\cite{gpufs} and GPUnet~\cite{gpunet} let GPU code request file and network operations that a host thread
carries out, and Genesys~\cite{genesys} generalizes this to system calls.
Intel SHMEM~\cite{ishmem} embeds OpenSHMEM calls in SYCL kernels and falls back to a host proxy through a ring
buffer; we borrow its mapping of device memory into the host for the completion word.
NCCL's device API~\cite{gin} offers load/store, multimem and GPU-initiated networking, the last with a GPU-to-CPU
proxy backend, and DeepEP~\cite{deepep} builds on it.
Baydamirli et al.~\cite{dissect} find that a tuned CPU proxy matches the direct GPU--NIC path at idle, and
UCCL-EP~\cite{ucclep} replaces GPU-initiated RDMA in expert-parallel communication with a GPU-to-CPU command channel
to multithreaded CPU proxies.
KIWI~\cite{kiwi} makes reverse offload a programmable interface and rebuilds MoE dispatch and combine on it.
ThunderEP~\cite{thunderep} reduces the polling cost of completion flags in CPU memory for expert-parallel
communication among PCIe-connected consumer GPUs.

\paragraph{GPU memory models.}
Litmus tests showed that GPUs exhibit weak behaviours that programmers do not expect~\cite{alglave}, that such
behaviours break real GPU applications~\cite{sorensen}, and how to make such testing more effective~\cite{mcmutants};
formal models define scoped synchronization for GPUs~\cite{hrf,ptxmm}.
These works concern memory that the GPU accesses coherently.
Section~\ref{sec:coherence} concerns host memory on a device that does not declare atomic access to it, where the
failures come from how the operations are carried out rather than from a weak ordering.

\section{Conclusion}

Ostinato showed on NVIDIA GPUs that a hybrid MoE layer can hand its cold experts to the CPU from GPU kernels.
The Arc Pro B60 does not declare atomic support for host memory. On it the mechanism needs either re-publication of the
completion word until the GPU acknowledges it, a workaround outside the device's guarantees, or, as we recommend, a
completion word in device memory mapped into the host, because plain loads and atomic loads of host memory both
fail in the ways we measured; it also needs an acquire before the result is read.
With those, the layer records into a device graph, and the hand-off's cost in the server falls from about
\MotivGlueMs\ms{} per token to its round trips, about 0.5\ms{} (48 of about \GraphOverheadDev\us).
That exposes the CPU expert step.
On a dual-socket Xeon, two things lengthen it: the CPU step slows down after each GPU phase, because the uncore
clock falls while the CPU waits for the GPU, and the kernel's batch-1 split leaves most threads idle.
Light DRAM traffic from spare cores during GPU phases and a finer, bit-identical split shorten the step from
\SevCpuBase{} to \SevCpuFinal\us{} per layer.
With SGLang's native XPU attention, a token takes \CmpFinalMin--\CmpFinalMax\ms, against
\CmpBridgeMin--\CmpBridgeMax\ms{} with the unchanged host-orchestrated bridge in the same sessions; that backend costs
0.8 points on GSM8K, and without it the answers are those of the unchanged path.
The CPU-side changes help the bridge as well (\NOneBridgeFix\ms), so on this platform most of the gain over the
unchanged bridge comes from the CPU, and the GPU-initiated hand-off itself is worth \NOneGainPct\% of a token.
The CPU step is still about as long as the GPU's part of the layer, so overlapping the two at batch sizes above
one~\cite{isomoe,cloudslo} is the natural next step.

\paragraph{Code availability.}
The kt-kernel changes (the hand-off threads' polling, the finer decode split, the C entry point and the mailbox as
\code{kt\_kernel.kt\_xpu\_mailbox}) are in pull request 2251 of \url{https://github.com/kvcache-ai/ktransformers},
and the SGLang integration in pull request 54308 of \url{https://github.com/sgl-project/sglang}; neither was merged
at the time of writing.
Appendix~\ref{app:setup} maps the prototype's settings to the released ones.

\paragraph{Notices and disclaimers.}
Performance varies by use, configuration and other factors; learn more at \url{https://www.intel.com/PerformanceIndex}.
Performance results are based on testing as of the dates shown and may not reflect all publicly available updates;
Appendix~\ref{app:setup} gives the configurations.
No product or component can be absolutely secure.
Your costs and results may vary.
Intel technologies may require enabled hardware, software or service activation.
\copyright{} Intel Corporation.
Intel, the Intel logo, Xeon and Arc are trademarks of Intel Corporation or its subsidiaries.
Other names and brands may be claimed as the property of others.

\bibliographystyle{plain}
\bibliography{refs}

\begin{thebibliography}{10}

\bibitem{alglave}
Jade Alglave, Mark Batty, Alastair~F. Donaldson, Ganesh Gopalakrishnan, Jeroen Ketema, Daniel Poetzl, Tyler Sorensen, and John Wickerson.
\newblock {GPU} concurrency: Weak behaviours and programming assumptions.
\newblock In {\em Proceedings of the 20th International Conference on Architectural Support for Programming Languages and Operating Systems (ASPLOS)}, pages 577--591, 2015.

\bibitem{dsinference}
Reza~Yazdani Aminabadi, Samyam Rajbhandari, Ammar~Ahmad Awan, Cheng Li, Du~Li, Elton Zheng, Olatunji Ruwase, Shaden Smith, Minjia Zhang, Jeff Rasley, and Yuxiong He.
\newblock {DeepSpeed-Inference}: Enabling efficient inference of transformer models at unprecedented scale.
\newblock In {\em SC22: International Conference for High Performance Computing, Networking, Storage and Analysis}, pages 1--15, 2022.

\bibitem{dissect}
Javid Baydamirli, Ismayil Ismayilov, Kaan Oktay, and Didem Unat.
\newblock {GPU}-initiated communication: Dissecting down to the bone.
\newblock arXiv:2610.01380, 2026.

\bibitem{ishmem}
Alex Brooks, Philip Marshall, David Ozog, Md. {Wasi-ur-Rahman}, Lawrence Stewart, and Rithwik Tom.
\newblock {Intel SHMEM}: {GPU}-initiated {OpenSHMEM} using {SYCL}.
\newblock arXiv:2409.20476, 2024.

\bibitem{moelightning}
Shiyi Cao, Shu Liu, Tyler Griggs, Peter Schafhalter, Xiaoxuan Liu, Ying Sheng, Joseph~E. Gonzalez, Matei Zaharia, and Ion Stoica.
\newblock {MoE-Lightning}: High-throughput {MoE} inference on memory-constrained {GPUs}.
\newblock In {\em Proceedings of the 30th ACM International Conference on Architectural Support for Programming Languages and Operating Systems (ASPLOS)}, pages 715--730, 2025.

\bibitem{ktransformers}
Hongtao Chen, Weiyu Xie, Boxin Zhang, Jingqi Tang, Jiahao Wang, Jianwei Dong, Shaoyuan Chen, Ziwei Yuan, Chen Lin, Chengyu Qiu, Yuening Zhu, Qingliang Ou, Jiaqi Liao, Xianglin Chen, Zhiyuan Ai, Yongwei Wu, and Mingxing Zhang.
\newblock {KTransformers}: Unleashing the full potential of {CPU/GPU} hybrid inference for {MoE} models.
\newblock In {\em Proceedings of the ACM SIGOPS 31st Symposium on Operating Systems Principles (SOSP)}, pages 1014--1029, 2025.

\bibitem{deepseekv3}
{DeepSeek-AI}.
\newblock {DeepSeek-V3} technical report.
\newblock arXiv:2412.19437, 2024.

\bibitem{deepep}
{DeepSeek-AI}.
\newblock {DeepEP}: an efficient expert-parallel communication library.
\newblock \url{https://github.com/deepseek-ai/DeepEP}, 2025.

\bibitem{llamacpp}
{ggml-org}.
\newblock llama.cpp: {LLM} inference in {C/C++}.
\newblock \url{https://github.com/ggml-org/llama.cpp}, 2026.

\bibitem{scavenger}
Neha Gholkar, Frank Mueller, and Barry Rountree.
\newblock Uncore power scavenger: A runtime for uncore power conservation on {HPC} systems.
\newblock In {\em Proceedings of the International Conference for High Performance Computing, Networking, Storage and Analysis (SC)}, pages 1--23, 2019.

\bibitem{isomoe}
Hang Gu, Teng Wang, Zhendong Zheng, Qianyu Cheng, Wenqi Lou, Lei Gong, Xi~Li, and Xuehai Zhou.
\newblock {IsoMoE}: Placement-invariant hybrid {CPU-GPU} {MoE} inference with lossless 12-bit experts.
\newblock arXiv:2611.27604, 2026.

\bibitem{hackenberg}
Daniel Hackenberg, Robert Sch{\"o}ne, Thomas Ilsche, Daniel Molka, Joseph Schuchart, and Robin Geyer.
\newblock An energy efficiency feature survey of the {Intel} {Haswell} processor.
\newblock In {\em IEEE International Parallel and Distributed Processing Symposium Workshop (IPDPSW)}, pages 896--904, 2015.

\bibitem{gin}
Khaled Hamidouche, John Bachan, Pak Markthub, Peter-Jan Gootzen, Elena Agostini, Sylvain Jeaugey, Aamir Shafi, Georgios Theodorakis, and Manjunath~Gorentla Venkata.
\newblock {GPU}-initiated networking for {NCCL}.
\newblock arXiv:2511.15076, 2025.

\bibitem{hrf}
Derek~R. Hower, Blake~A. Hechtman, Bradford~M. Beckmann, Benedict~R. Gaster, Mark~D. Hill, Steven~K. Reinhardt, and David~A. Wood.
\newblock Heterogeneous-race-free memory models.
\newblock In {\em Proceedings of the 19th International Conference on Architectural Support for Programming Languages and Operating Systems (ASPLOS)}, pages 427--440, 2014.

\bibitem{huangcollab}
En-Ming Huang, Li-Shang Lin, and Chun-Yi Lee.
\newblock Efficient {CPU-GPU} collaborative inference for {MoE}-based {LLMs} on memory-limited systems.
\newblock arXiv:2512.16473, 2025.

\bibitem{ishmemsrc}
{Intel Corporation}.
\newblock {Intel SHMEM} source code, release 1.5.2.
\newblock \url{https://github.com/oneapi-src/ishmem}, 2025.

\bibitem{sdm}
{Intel Corporation}.
\newblock {Intel 64 and IA-32 Architectures Software Developer's Manual}, volume 2: {UMONITOR}, {UMWAIT}, {TPAUSE}.
\newblock \url{https://www.intel.com/sdm}, 2026.
\newblock Order number 325462.

\bibitem{syclgraph}
{Intel Corporation}.
\newblock {sycl\_ext\_oneapi\_graph}: {DPC++} command graph extension.
\newblock \url{https://github.com/intel/llvm/blob/sycl/sycl/doc/extensions/experimental/sycl_ext_oneapi_graph.asciidoc}, 2026.

\bibitem{dpcpphosttask}
{Intel Corporation}.
\newblock {[SYCL][Graph]} allow capturing restricted host tasks in native recording mode.
\newblock intel/llvm pull request 22143, \url{https://github.com/intel/llvm/pull/22143}, 2026.
\newblock Merged 9 July 2026.

\bibitem{fiddler}
Keisuke Kamahori, Tian Tang, Yile Gu, Kan Zhu, and Baris Kasikci.
\newblock Fiddler: {CPU-GPU} orchestration for fast inference of mixture-of-experts models.
\newblock In {\em International Conference on Learning Representations (ICLR)}, 2025.
\newblock arXiv:2402.07033.

\bibitem{ktsrc}
{KVCache.AI}.
\newblock {KTransformers} and the kt-kernel {CPU} inference library.
\newblock \url{https://github.com/kvcache-ai/ktransformers}, 2026.

\bibitem{thunderep}
Jaehwan Lee, Sangmin Lee, Chaewon Kim, Junsik Shin, and Jaejin Lee.
\newblock Efficient expert-parallel communication on {PCIe}-connected consumer {GPUs}.
\newblock arXiv:2609.40093, 2026.

\bibitem{mcmutants}
Reese Levine, Tianhao Guo, Mingun Cho, Alan Baker, Raph Levien, David Neto, Andrew Quinn, and Tyler Sorensen.
\newblock {MC Mutants}: Evaluating and improving testing for memory consistency specifications.
\newblock In {\em Proceedings of the 28th ACM International Conference on Architectural Support for Programming Languages and Operating Systems (ASPLOS)}, pages 473--488, 2023.

\bibitem{moebalance}
Tiantian Lin, Xiaohang Wang, Yingtao Jiang, Amit~Kumar Singh, and Kui Ren.
\newblock {MoE-Balance}: Unleashing the full potential of {CPU-GPU} heterogeneity for efficient {MoE} inference.
\newblock In {\em Proceedings of the 63rd ACM/IEEE Design Automation Conference (DAC)}, pages 1--7, 2026.

\bibitem{ptxmm}
Daniel Lustig, Sameer Sahasrabuddhe, and Olivier Giroux.
\newblock A formal analysis of the {NVIDIA} {PTX} memory consistency model.
\newblock In {\em Proceedings of the 24th International Conference on Architectural Support for Programming Languages and Operating Systems (ASPLOS)}, pages 257--270, 2019.

\bibitem{lvadaptive}
Wenhui Lv, Yunming Liao, Hongli Xu, Yang Xu, and Junhao Cheng.
\newblock Efficient {CPU-GPU} collaborative {MoE} inference via adaptive expert assignment.
\newblock arXiv:2610.23006, 2026.

\bibitem{ucclep}
Ziming Mao, Yihan Zhang, Chihan Cui, Zhen Huang, Kaichao You, Zhongjie Chen, Zhiying Xu, Zhenyu Gu, Scott Shenker, Costin Raiciu, Yang Zhou, and Ion Stoica.
\newblock {UCCL-EP}: Portable expert-parallel communication.
\newblock arXiv:2512.19849, 2025.

\bibitem{cudagraphs}
{NVIDIA Corporation}.
\newblock {CUDA} {C++} programming guide: {CUDA} graphs.
\newblock \url{https://docs.nvidia.com/cuda/cuda-c-programming-guide/}, 2026.

\bibitem{trimoe}
Yudong Pan, Yintao He, Tianhua Han, Lian Liu, Shixin Zhao, Zhirong Chen, Mengdi Wang, Cangyuan Li, Yinhe Han, and Ying Wang.
\newblock {TriMoE}: Augmenting {GPU} with {AMX}-enabled {CPU} and {DIMM-NDP} for high-throughput {MoE} inference via offloading.
\newblock arXiv:2603.01058, 2026.

\bibitem{schone}
Robert Sch{\"o}ne, Thomas Ilsche, Mario Bielert, Andreas Gocht, and Daniel Hackenberg.
\newblock Energy efficiency features of the {Intel Skylake-SP} processor and their impact on performance.
\newblock arXiv:1905.12468, 2019.

\bibitem{sglangsrc}
{SGLang Team}.
\newblock {SGLang}: a high-performance serving framework for large language models.
\newblock \url{https://github.com/sgl-project/sglang}, 2026.

\bibitem{gpufs}
Mark Silberstein, Bryan Ford, Idit Keidar, and Emmett Witchel.
\newblock {GPUfs}: Integrating a file system with {GPUs}.
\newblock In {\em Proceedings of the 18th International Conference on Architectural Support for Programming Languages and Operating Systems (ASPLOS)}, pages 485--498, 2013.

\bibitem{gpunet}
Mark Silberstein, Sangman Kim, Seonggu Huh, Xinya Zhang, Yige Hu, Amir Wated, and Emmett Witchel.
\newblock {GPUnet}: Networking abstractions for {GPU} programs.
\newblock {\em ACM Transactions on Computer Systems}, 34(3):1--31, 2016.

\bibitem{coxmoe}
Muyoung Son, Yi~Chen, Seungjae Yoo, Soongyu Choi, and Joo-Young Kim.
\newblock {CoX-MoE}: Coalesced expert execution for high-throughput {MoE} inference with {AMX}-enabled {CPU-GPU} co-execution.
\newblock arXiv:2605.17889, 2026.

\bibitem{powerinfer}
Yixin Song, Zeyu Mi, Haotong Xie, and Haibo Chen.
\newblock {PowerInfer}: Fast large language model serving with a consumer-grade {GPU}.
\newblock In {\em Proceedings of the ACM SIGOPS 30th Symposium on Operating Systems Principles (SOSP)}, pages 590--606, 2024.

\bibitem{sorensen}
Tyler Sorensen and Alastair~F. Donaldson.
\newblock Exposing errors related to weak memory in {GPU} applications.
\newblock In {\em Proceedings of the 37th ACM SIGPLAN Conference on Programming Language Design and Implementation (PLDI)}, pages 100--113, 2016.

\bibitem{sycl2020}
{The Khronos SYCL Working Group}.
\newblock {SYCL} 2020 specification.
\newblock \url{https://registry.khronos.org/SYCL/specs/sycl-2020/html/sycl-2020.html}, 2020.

\bibitem{linuxuncore}
{The Linux kernel documentation}.
\newblock Intel uncore frequency scaling.
\newblock \url{https://docs.kernel.org/admin-guide/pm/intel_uncore_frequency_scaling.html}, 2026.
\newblock Accessed 5 December 2026.

\bibitem{levelzero}
{UXL Foundation}.
\newblock {oneAPI Level Zero} specification.
\newblock \url{https://oneapi-src.github.io/level-zero-spec/level-zero/latest/index.html}, 2026.

\bibitem{genesys}
Jan Vesel{\'y}, Arkaprava Basu, Abhishek Bhattacharjee, Gabriel~H. Loh, Mark Oskin, and Steven~K. Reinhardt.
\newblock Generic system calls for {GPUs}.
\newblock In {\em ACM/IEEE 45th Annual International Symposium on Computer Architecture (ISCA)}, pages 843--856, 2018.

\bibitem{cloudslo}
Wenxin Wang, Yule Hou, Yu~Ji, Peng Qu, and Youhui Zhang.
\newblock Achieving cloud-grade {SLOs} for local mixture-of-experts inference through {CPU-GPU} hybrid design.
\newblock arXiv:2606.10493, 2026.

\bibitem{kiwi}
Jiakun Yan, Shiksha Patel, David Sidler, Gengyu Rao, Brandon Potter, and Bradford Beckmann.
\newblock A fast, programmable {GPU-to-CPU} invocation layer for {GPU}-initiated communication.
\newblock arXiv:2611.23848, 2026.

\bibitem{qwen3}
An~Yang, Anfeng Li, Baosong Yang, Beichen Zhang, Binyuan Hui, Bo~Zheng, Bowen Yu, Chang Gao, et~al.
\newblock {Qwen3} technical report.
\newblock arXiv:2505.09388, 2025.

\bibitem{freetoken}
Shuo Yang, Xiaoze Fan, Melissa Pan, Haocheng Xi, Zhe Wang, Shanlin Sun, Kurt Keutzer, Song Han, Matei Zaharia, Chenfeng Xu, and Ion Stoica.
\newblock {FreeToken}: Efficient edge-native {MoE} serving with bandwidth-adaptive execution.
\newblock arXiv:2608.16157, 2026.

\bibitem{hinamoe}
Weiling Yang, Junwen Zhang, Dezun Dong, Jianbin Fang, Enda Yu, Zhe Bai, and Xiaopeng Deng.
\newblock {HiNa-MoE}: High-performance, non-intrusive {MoE} inference on {CPUs} with matrix engines.
\newblock arXiv:2610.05123, 2026.

\bibitem{daop}
Yujie Zhang, Shivam Aggarwal, and Tulika Mitra.
\newblock {DAOP}: Data-aware offloading and predictive pre-calculation for efficient {MoE} inference.
\newblock In {\em Design, Automation \& Test in Europe Conference (DATE)}, pages 1--7, 2025.

\bibitem{sglang}
Lianmin Zheng, Liangsheng Yin, Zhiqiang Xie, Chuyue Sun, Jeff Huang, Cody~Hao Yu, Shiyi Cao, Christos Kozyrakis, Ion Stoica, Joseph~E. Gonzalez, Clark Barrett, and Ying Sheng.
\newblock {SGLang}: Efficient execution of structured language model programs.
\newblock In {\em Advances in Neural Information Processing Systems 37 (NeurIPS)}, pages 62557--62583, 2024.

\bibitem{adaoffload}
William~X. Zheng, Zhongjie Chen, Shuo Yang, Ziming Mao, Xiaoze Fan, Yi~Pan, Kunjun Li, Hanfei Yu, Chenfeng Xu, Yang Zhou, Rishabh Iyer, and Ion Stoica.
\newblock Multi-{GPU} {MoE} inference with adaptive expert offloading.
\newblock arXiv:2611.10219, 2026.

\bibitem{magus}
Zhong Zheng, Seyfal Sultanov, Michael~E. Papka, and Zhiling Lan.
\newblock Exploring uncore frequency scaling for heterogeneous computing.
\newblock arXiv:2502.03796, 2025.

\bibitem{hybrimoe}
Shuzhang Zhong, Yanfan Sun, Ling Liang, Runsheng Wang, Ru~Huang, and Meng Li.
\newblock {HybriMoE}: Hybrid {CPU-GPU} scheduling and cache management for efficient {MoE} inference.
\newblock In {\em 62nd ACM/IEEE Design Automation Conference (DAC)}, pages 1--7, 2025.

\bibitem{apto}
Zihang Zhong, Jiali Wang, and Rong Chen.
\newblock Apto: Self-adaptive {CPU-GPU} hybrid {MoE} inference on shared {PCs}.
\newblock arXiv:2611.01859, 2026.

\bibitem{ostinato}
Junning Zhu and Jianxiong Guo.
\newblock Ostinato: Low-latency {CPU-GPU} {MoE} inference for local agents.
\newblock arXiv:2611.11533, 2026.
\newblock Version 2, 25 November 2026.

\end{thebibliography}

\appendix
\section{Experimental details}
\label{app:setup}

\paragraph{Hardware.}
Two Xeon 6980P (2 NUMA nodes, 128 cores each, AMX-BF16), 500\,GB of DDR5-6400 (16 of 24 channels populated),
eight Arc Pro B60 (24\,GB), each on its own PCIe root port.
Every experiment uses one card, and the probes in Sections~\ref{sec:evalwait}--\ref{sec:isolation} ran while no server was running on their card.
SMT is on (512 logical CPUs; NUMA node 0 is CPUs 0--127 and 256--383), each socket has 504\,MiB of L3, turbo is on and
C-states up to C6P are enabled. GPU software: compute runtime 26.27.39122.11 (Level Zero driver 1.15.39122), Level
Zero loader 1.28.0, GuC firmware 70.45.2 and HuC firmware 8.2.10, on the \code{xe} driver of Linux 6.17.0.
Each B60 exposes a 32\,GiB resizable BAR and links to its root port through a switch on the card, at up to PCIe 5.0
x8 (the switch's link to the GPU function reports a nominal 2.5\,GT/s x1).
The session of 30 November and 1 December ran on one card and everything from 3 December on another.
When we checked on 5 December, after a reboot, the first card's link had trained at 5\,GT/s and moved 3.6\,GB/s
from host to device, against 26\,GB/s on the second card; in the earlier session the bridge moved 64\,KB each way
within 16\us{} per layer at 16 tokens (Table~\ref{tab:layers}), so the first card's link was then at least
8\,GB/s.
Its GPU function has PCIe AtomicOp requests disabled and the switch on the card does not route AtomicOps
(\code{lspci}: \code{AtomicOpsCtl: ReqEn-} and \code{AtomicOpsCap: Routing-}), although the root ports could
complete them.

\paragraph{Server.}
Every server is launched as below; \code{GRAPH} is \code{full} or \code{breakable}.
\begin{lstlisting}[language=bash,basicstyle=\ttfamily\scriptsize]
python -m sglang.launch_server --model-path $CKPT \
  --device xpu --tp 1 --kt-method BF16 \
  --kt-weight-path $CKPT --kt-num-gpu-experts 24 \
  --kt-cpuinfer 120 --kt-threadpool-count 2 \
  --cuda-graph-backend-decode $GRAPH \
  --cuda-graph-bs-decode 1 2 4 8 16 \
  --disable-prefill-cuda-graph \
  --context-length 8192 --max-running-requests 16
\end{lstlisting}
Everything else is SGLang's default for this model on XPU: Triton attention, page size 1, chunked prefill 4096,
radix cache on.
Every server also passes \code{-{}-trust-remote-code} and runs with \code{KT\_HANDOFF\_SPIN\_US=2000} (the hand-off
threads' polling of Section~\ref{sec:eval}), \code{KT\_XPU\_BRIDGE=l0} and \code{RenderCompressedBuffersEnabled=0};
the wait is bounded by the default \code{SGLANG\_KT\_GPU\_INITIATED\_MAX\_POLLS=4000000}.
A server that failed to start was launched again; Section~\ref{sec:faster} counts those failures.
The GPU-initiated path is enabled with \code{SGLANG\_KT\_GPU\_INITIATED\_MAX\_TOKENS=64}, and an environment
variable of the mailbox extension selects the completion word's placement.
Hot placement adds \code{-{}-init-expert-location} with a map that orders each layer's experts by their routing
counts on GSM8K test questions 600--999, which do not overlap the 200 evaluation questions.

\paragraph{Decode latency.}
For each prompt the client measures the latency of a greedy request for 1 token and for 129 tokens with
\code{ignore\_eos}, three times each, and reports the difference of the medians divided by 128.
The servers without CPU work, or without the hand-off, are timing instruments only: their outputs are not
meaningful.

\paragraph{Proxy statistics.}
For the breakdown in Section~\ref{sec:breakdown} the proxy accumulates the time inside the CPU expert kernel and
the time from publishing \code{done} to the next request, and writes them out whenever it goes idle.
A busy period that served exactly $48 \times 128$ requests is one request's decode.

\paragraph{Probes.}
The visibility probe sends a 4\,KB payload, the CPU answers 400\us{} after it sees the request, and the wait kernel
gives up after 20\,000 polls; each variant runs 500 round trips.
The verification kernel compares three elements (first, middle and last) of every copied result with the expected
value on the device; in the repeat of 5 December it compares all 2\,048, and a control that compares against wrong
expected values flags every element.
The second process in the sharing experiments runs batches of $64 \times 2048$ by $2048 \times 2048$ BF16 matrix
products on the same card for the whole run.
The 48-layer benchmarks load the model's real expert weights into kt-kernel and replace the GPU experts with one
$2048 \times 2048$ BF16 matrix-vector product per layer.

\paragraph{CPU settings in Section~\ref{sec:faster}.}
{\raggedright
kt-kernel pins its workers to cores 0--59 and 128--187; the keep-warm helpers use cores 120--123 and 248--251.
For the utilization numbers we assign each socket's cores to its three compute dies by core id (0--42, 64--106 and
128--169) and take the dies to be the uncore domains 0--2 in that order; the mapping is our assumption.
The finer split is selected with \code{KT\_DECODE\_N\_SPLIT=64} and \code{KT\_DECODE\_N\_SPLIT\_DOWN=0} (down
projection as shipped; both must be set, because \code{KT\_DECODE\_N\_SPLIT\_DOWN} defaults to
\code{KT\_DECODE\_N\_SPLIT}), the helpers with \code{KT\_GI\_KEEPWARM\_CPUS}.
The host's CPU governor is \code{powersave} with energy preference \code{balance\_performance} and
energy-performance bias 6, except in the \code{performance} windows of Table~\ref{tab:gov}, which were set with
\code{cpupower frequency-set -g performance} and restored afterwards; the uncore's limits are 0.8--2.2\,GHz on six
of its ten frequency domains and 0.8--2.5\,GHz on the other four, with efficiency-latency control thresholds of 11\%
and 95\% and floors of 1.2 and 0.8\,GHz respectively, under both governors.
For Table~\ref{tab:uncore} a root process on core 126 read every domain's \code{current\_freq\_khz}, the RAPL
energy counters and the B60's energy counter every 5\,ms.
The raised uncore minimum was set by writing each domain's maximum to its \code{min\_freq\_khz} for at most
4~minutes per benchmark run and 6~minutes per server launch (Table~\ref{tab:power}), after which the saved limits
were written back; a watchdog would have restored them otherwise.
For Table~\ref{tab:power} the same sampler read every 10\,ms, and per-CPU utilization came from \code{/proc/stat}
every 20\,ms on core 127.
The py-spy profile of Section~\ref{sec:eval} used py-spy 0.4.2 with \code{record -{}-rate 200 -{}-duration 6
-{}-nonblocking -{}-idle -{}-format raw} on the scheduler process during an extra batch-1 probe; only stacks of the
forward pass are counted.
The phase profile uses a separate kt-kernel build with its \code{FORWARD\_TIME\_PROFILE} switch on.\par}

\paragraph{Released code.}
{\raggedright
The measurements in this paper used a prototype of the mailbox (\code{kt\_gi\_mailbox}) and local kt-kernel
builds. The released module is a port of the same kernels and proxy with renamed settings: \code{KT\_GI\_}$X$
became \code{KT\_XPU\_MAILBOX\_}$X$ for $X$ = \code{DONE}, \code{KEEPWARM\_CPUS}, \code{KEEPWARM\_PAUSE\_US},
\code{SPIN\_US} and \code{STATS\_FILE}, and \code{KT\_GI\_MODE=1} (answer zeros) became
\code{KT\_XPU\_MAILBOX\_ZERO\_ANSWER=1}; the prototype's CPU-slot statistics and its proxy pinning
(\code{KT\_GI\_PROXY\_CPU}, used only for the pinned rows of Section~\ref{sec:faster}) were left out.
\code{SGLANG\_KT\_GPU\_INITIATED\_MAX\_TOKENS}, \code{SGLANG\_KT\_GPU\_INITIATED\_MAX\_POLLS},
\code{KT\_HANDOFF\_SPIN\_US} and the decode-split variables are unchanged.
Both SGLang trees, the prototype's and the one built for the check below, also carry the changes of two further
SGLang pull requests: 45183 (kt-kernel's mask of GPU-resident experts) and 41218 (dataclass outputs from breakable
decode graphs, which the bridge baseline needs).
Built from the two pull requests and run on the same day under the \code{performance} governor (\PrLaunches{}
launches, interleaved), the final configuration takes \PrFinal{} [\PrFinalMin--\PrFinalMax]\ms{} per token with a CPU step of
\PrFinalCpu\us, the unchanged GPU-initiated path \PrBase{} [\PrBaseMin--\PrBaseMax]\ms{} and the host-orchestrated
bridge \PrBridge{} [\PrBridgeMin--\PrBridgeMax]\ms; GSM8K (seed 0)
scores \PrGsm\% at \PrTput{} tokens/s.\par}

\paragraph{Accuracy.}
sgl-eval 0.1.3, GSM8K, 200 questions, 16 concurrent requests, chat template with \code{enable\_thinking=false},
temperature 0.7, top-$p$ 0.8, at most 1024 new tokens, seed 0; the full-test-set runs of Section~\ref{sec:e2e7} use
the same settings with all \FullBaseN{} questions.
The paired comparison counts the questions that exactly one of two runs answers correctly (sgl-eval's per-question
\code{symbolic\_correct}) and applies a two-sided exact binomial (McNemar) test to those counts.

\end{document}